\documentclass[]{aa}

\newcommand*{\Hbeta}{H\ensuremath{\beta}\ }

\newcommand*{\Lya}{Ly\ensuremath{\alpha}\ }
\newcommand*{\HeII}{He\,{\scshape ii}\ }
\newcommand*{\OIII}{[O\,{\scshape iii}]\ }

\newcommand*{\funit}{10^{-19}\,\mathrm{erg\,s^{-1}\,cm^{-2}}}

\usepackage{graphicx}
\usepackage{multirow} 
\usepackage{booktabs} 

\usepackage[colorlinks=true,linkcolor=red,urlcolor=red,citecolor=blue]{hyperref}

\usepackage{txfonts}

\newcommand{\myemail}{antonello.calabro@inaf.it}

\usepackage{multirow,array}

\usepackage{tikz}

\definecolor{lime}{HTML}{A6CE39}
\DeclareRobustCommand{\orcidicon}{%
    \begin{tikzpicture}
    \draw[lime, fill=lime] (0,0) 
    circle [radius=0.16] 
    node[white] {{\fontfamily{qag}\selectfont \tiny ID}};
    \draw[white, fill=white] (-0.0625,0.095) 
    circle [radius=0.007];
    \end{tikzpicture}
    \hspace{-2mm}
}

\foreach \x in {A, ..., Z}{%
    \expandafter\xdef\csname orcid\x\endcsname{\noexpand\href{https://orcid.org/\csname orcidauthor\x\endcsname}{\noexpand\orcidicon}}
}

\usepackage[rightcaption]{sidecap}

\begin{document}

\title{Searching for Population III stars: first constraints from a JWST/NIRSpec IFU survey around massive galaxies at reionization}  

\author{
A.Calabr{\`o}\inst{1}   
\and L.Pentericci\inst{1}
\and A.Venditti\inst{2}
\and E.Parlanti\inst{3}
\and S.Knabel\inst{4}
\and A.Fontana\inst{1}
\and T.Treu\inst{4}
\and L.Graziani\inst{5}
\and R.Valli\inst{6}
\and M.Castellano\inst{1}
\and M.Giavalisco\inst{7}
\and M.Dickinson\inst{8}
\and S.Finkelstein\inst{2}
\and A.Arroyo-Polonio\inst{1}
\and D.Bevacqua\inst{1}
\and S.Carniani\inst{3}
\and C.Di Cesare\inst{6}
\and G.Gandolfi\inst{1}
\and M.Llerena\inst{1}
\and S.Mascia\inst{6}
\and T.Morishita\inst{9}
\and L.Napolitano\inst{1}
\and B.P{\'e}rez-D{\'i}az\inst{1}
\and P.Santini\inst{1}
\and R.Schneider\inst{5}
\and A.Trinca\inst{1}
\and R.Tripodi\inst{1}
\and E.Vanzella\inst{10}
\and G.Venturi\inst{3,11}
}

\institute{INAF - Osservatorio Astronomico di Roma, via Frascati 33, 00078, Monte Porzio Catone, Italy (\myemail) 
\and The University of Texas at Austin, 2515 Speedway Blvd Stop C1400, Austin, TX 78712, USA 
\and Scuola Normale Superiore, Piazza dei Cavalieri 7, I-56126 Pisa, Italy 
\and Department of Physics and Astronomy, University of California, Los Angeles, CA 90095, USA 
\and  Dipartimento di Fisica, Sapienza, Università di Roma, Piazzale Aldo Moro 5, 00185, Roma, Italy 
\and Institute of Science and Technology Austria (ISTA), Am Campus 1, 3400 Klosterneuburg, Austria 
\and Department of Astronomy, University of Massachusetts Amherst, 710 North Pleasant Street, Amherst, MA 01003-9305, USA 
\and NSF's National Optical-Infrared Astronomy Research Laboratory, 950 North Cherry Avenue, Tucson, AZ 85719, USA 
\and Astronomical Institute, Graduate School of Science, Tohoku University, 6-3 Aoba, Sendai 980-8578, Japan 
\and INAF - Osservatorio di Astrofisica e Scienza dello Spazio di Bologna, Via Piero Gobetti 93/3, 40129 Bologna, Italy 
\and INAF, Osservatorio Astrofisico di Arcetri, Largo E. Fermi 5, I-50125, Florence, Italy 
}
\date{Submitted to A\&A}
\abstract 
{
We present JWST/NIRSpec medium-resolution integral-field spectroscopy of eight massive galaxies at $7<z<9.5$ from the GO~7014 survey. Motivated by the discovery of Hebe near GN-z11 at $z=10.6$ and other exceptionally bright (L$_{\rm HeII} \sim 10^{42}$ erg/s) He\,\textsc{ii}-emitting Pop~III candidates at lower redshifts, we systematically search for pristine Pop~III clumps showing He\,\textsc{ii} $\lambda1640$ emission spatially coincident with hydrogen recombination lines and lacking detectable metal-line counterparts, reaching a representative He\,\textsc{ii} luminosity limit of $3.8\times10^{41}\,\mathrm{erg\,s^{-1}}$. We find no robust Pop~III clumps resembling the brightest candidates reported in the literature. We derive a $1\sigma$ upper limit of $23\%$ on the incidence of such luminous Pop~III clumps around massive galaxies ($M_\star>10^9\,M_\odot$) and a corresponding number-density upper limit of $1.2$-$3.4$ $\times10^{-5}\,\mathrm{cMpc}^{-3}$ (for two different assumptions of the SMF) at $z\simeq8$. These observational limits remain consistent with theoretical predictions, primarily owing to the rapid fading of He\,\textsc{ii} emission following a burst of star-formation, which restricts our sensitivity to the brief luminous phase of very young ($\lesssim1$ Myr) Pop~III populations. Larger samples and deeper IFU spectroscopy will be essential to uncover the bulk of intrinsically fainter Pop~III clumps and to place tighter constraints on competing theoretical predictions for late primordial star formation. Furthermore, our observational limits provide valuable benchmarks for future Pop~III models incorporating interacting binaries, stripped He-naked stars, and alternative stellar chemical compositions.
}


\titlerunning{\footnotesize Searching for Population III stars around massive galaxies at $7<z<9.5$}
\authorrunning{A.Calabr\`o et al.}
 \maketitle
\section{Introduction }\label{sec:introduction}

The first generation of stars, known as Population III (Pop III) stars, is thought to play a pivotal role in the evolution of the early Universe \citep{bromm04,bromm09,klessen23}. Formed from the pristine, metal-free gas left over from Big Bang nucleosynthesis \citep{bromm99,abel02}, these stars provide the first sources of heavy-element enrichment, guiding the transition towards metal-enriched Population II star formation \citep{heger02,bromm03,schneider03}. Through radiative, mechanical, and chemical feedback, they regulate subsequent star formation in the first dark matter halos \citep{whalen04,bromm11}, while their intense ionizing radiation may also contribute to the early stages of cosmic reionization \citep{barkana01,schaerer02}. Their remnants may also provide the seeds for the first massive black holes \citep{schneider02,volonteri05,valiante16,smith18,trinca23}.

Pop III stars are expected to be very massive, with typical masses of tens to several hundreds of solar masses \citep[e.g.,][]{bromm04,hirano15}, very hot (effective temperatures of $\sim10^5$ K), and extremely luminous, hence copious producers of hydrogen- and helium-ionizing photons \citep{tumlinson01,schaerer02,schaerer03}. Thanks to their hard ionizing spectra, they produce a distinctive set of nebular features in the rest-frame UV and optical. In particular, they emit strong \HeII $\lambda1640$ and \HeII $\lambda4686$ recombination lines with large rest-frame equivalent widths ($\mathrm{EW} > 20$ \AA), and even brighter Ly$\alpha$ emission and Balmer lines, while metal lines are entirely absent if they are caught in an early phase before self-pollution begins \citep{tumlinson01,schaerer03}. 
%
Photoionization models indicate that \HeII emission above $L(\mathrm{He\,II}) \approx 10^{41}$ erg s$^{-1}$ provides a physical threshold above which Pop III stars cannot be confused with Pop II stars under standard assumptions \citep{venditti26}. Moreover, the absence of bright metal lines and of broad permitted-line components can be used to distinguish them from AGNs, which are also important producers of \HeII. These unique spectral signatures of Pop III stars are, however, short-lived. Their strong \HeII emission and large equivalent width are sustained only while the hottest and most massive stars are alive, that is, approximately for the first few Myr after the onset of star formation, and they fade quickly as the stellar population ages \citep{schaerer03,katz23,rusta26,venditti26}, becoming undetected or not distinguishable from later stellar populations. 

While the first Pop III stars are predicted to form at $z \gtrsim 15$, Pop III star formation can continue at much lower redshifts in pristine pockets of gas due to inhomogeneous and inefficient mixing of metals in galactic halos after the first star-formation episodes \citep{scannapieco03,furlanetto05,tornatore07,maio10,jaacks18,sarmento19,sarmento22}. In particular, several models and simulations predict that Pop III star formation continues down to the epoch of reionization (EoR), with the abundance of Pop III-hosting halos peaking at $z \sim 7$-$12$, and decreasing at lower redshifts \citep{pallottini14,sarmento18,sarmento19,sarmento22,venditti23}. Consequently, detecting Pop III stars has become one of the primary objectives of JWST observations, as JWST is currently the only facility with the required combination of sensitivity, resolution, and spectral coverage to identify these clumps at the EoR, or at least the most luminous members of this population.

Over the last few years, JWST has indeed revealed a growing number of candidate Pop III systems at intermediate and high redshift, including the strong \HeII emitter RX J2129–z8He II at $z = 8.16$ \citep{wang24}, the GNHeII J1236+6215 system at $z\simeq 3$ \citep{mondal25}, and \textit{the Blueberry} at $z=5.94$ \citep{roberts26}. Some candidates are identified through their extremely low metallicity ($<$ few percent solar), estimated from the \OIII$5007$/\Hbeta upper limits, such as MPG-CR3 at $z=3.19$ \citep{cai25}, LAP2 at $z \simeq 4$ \citep{vanzella26}, LAP1 at $z = 6.6$ \citep{vanzella23,nakajima25}, and EXCELS-63107 at $z=8.27$ \citep{cullen25}. Recently, in one of these extremely metal poor galaxies dubbed AMORE6 at $z = 5.7$ \citep{morishita26a,morishita26b}, \OIII$5007$ and \HeII were also detected thanks to very deep, medium resolution (R$=1200$) spectroscopic observations from the DAJE survey (Treu et al. in prep), revealing extreme ionizing radiation fields and nearly pristine conditions with a gas-phase metallicity of $10^{-3}$-$10^{-4}$ solar \citep{morishita26b,curti26}.  

One of the most interesting findings to date is a Pop III clump candidate at $z = 10.6$ dubbed Hebe, located at a projected distance of $\sim3$ pkpc from the galaxy GN-z11. A \HeII $\lambda1640$ feature at this position was first identified in NIRSpec-MSA observations by \citet{maiolino24}. Deeper, high-resolution NIRSpec-IFU data later revealed a spatially coincident H$\gamma$ line at the same redshift \citep{ubler26}, and confirmed the \HeII emission with no spatially coincident metal lines detections \citep{maiolino26}. The high \HeII equivalent width ($\mathrm{EW} > 20$ \AA) 
and the \HeII/H$\gamma$ ratio of $\sim 0.5$ are interpreted as consistent with photoionization dominated by Pop III stars and with a top-heavy IMF \citep{maiolino24,ubler26,rusta26,jeon26}. Hebe is a relatively faint source, with 
an inferred Pop III stellar mass of $10^5$-$10^6\,M_\odot$ \citep{rusta26}, corresponding to a star-formation rate (SFR) of $1\,M_\odot\,\mathrm{yr}^{-1}$ for a top-heavy IMF. 
However, Hebe was found serendipitously as a by-product of the GN-z11 observations and therefore cannot tell us how common such systems are, nor in which environments they preferentially arise. Where and when, and in what numbers, Pop III clumps form therefore remains largely uncertain. 

Theory nonetheless can offer some guidance on where to look. Several recent works indicate that the fraction of galaxies hosting Pop III clumps within their halos (at distances of a few to $\sim10$ kpc) is higher among massive galaxies (M$_\star \gtrsim 10^9$ M$_\odot$) than among low-mass systems. In those regions, the gas can remain unpolluted by the metals produced in the central galaxy due to inefficient mixing or pristine gas accretion \citep{liu20,bennett20,yajima23,riaz22}. Moreover, massive halos may produce brighter starbursts than faint minihalos, according to \citet{greif06,greif08,bromm09,sugimura24,jeong26}.    
Hebe is consistent with this scenario, as GN-z11 is exceptionally massive for its epoch, with $M_\star \sim 10^9\,M_\odot$ \citep{bunker23}. Performing a zoom-in simulation of a GN-z11 analog, \citet{visbal26} suggest that overdense environments associated with massive halos may provide favourable sites for late Pop III star formation, as higher baryon–dark matter streaming velocities ($v_{\rm bc}$) allow halos to remain chemically pristine for longer. 
Galaxy interactions and mergers may further boost Pop III star-formation, as they may generate compressive tidal fields that favour the collapse of pristine gas pockets in the outskirts of galaxies. According to the simulations in \citet{magnus23}, mergers play a significant role in accelerating Pop III star formation during the EoR.

The first measurement of the \HeII luminosity in Hebe ($=7.7 \times 10^{41}$ erg/s) additionally suggested that we could search for similar clumps at lower redshifts around a larger sample of massive galaxies with a relatively modest observational effort of $\sim 2$-$4$ hours of integration per galaxy. 
Based on these considerations, we performed the first systematic survey with NIRSpec IFU to search for Pop III star-formation in and around $8$ massive galaxies at $z \sim 7$-$9.4$ (JWST GO 7014, P.I. A.Calabr{\`o}), most of which show signs of interactions and merging. We limited the redshift range to $9.4$ in order to probe Ly$\alpha$, \HeII $\lambda1640$, H$\gamma$, H$\beta$, and [OIII]$5007$ with NIRSpec, which is the only IFU instrument able to cover these lines simultaneously at such high redshifts. 
Taking the \HeII luminosity L$_{\rm HeII}$ originally estimated for Hebe by \citet{maiolino24} as a reference, we requested observations with the G140M/F100LP grating-filter combination 
to detect \HeII a factor of $\sim 2$ fainter than the original estimate for Hebe, down to L$_{\rm HeII}$ of $3.8 \times 10^{41}\,\mathrm{erg\,s^{-1}}$. This limit would also easily detect the \HeII from Pop III clumps similar to other promising candidates found at lower redshifts, such as GNHeII J1236 at $z \simeq 3$ \citep{mondal25}, the Blueberry at $z \simeq 6$ \citep{roberts26}, and RX J2129-z8HeII at $z\simeq 8$ \citep{wang24}, which all have an estimated \HeII luminosity of $\sim 10^{42}$ erg/s. Additional observations with G395M/F290LP were also requested to cover the rest-frame optical emission lines. 
The IFU is also essential for our purposes. MSA-based surveys conducted so far might have completely missed faint, compact, and off-centered clumps, as the MSA shutter footprint samples only a tiny part of the host's surroundings \citep{venditti24}. Indeed, Hebe was discovered serendipitously thanks to its specific MSA orientation, and could have been missed with a different orientation. In contrast, the IFU allows us to search for off-centered clumps within an area of $\sim$ 9\,arcsec$^2$ ($\sim 225$ kpc$^2$ at $z \sim 8$, the median redshift of our sample) in a single pointing.  

This paper is organized as follows. We present the sample and the general design of the survey in Section \ref{methodology}. In Section \ref{sec:results}, we present our observational constraints on the abundance of bright Pop III clumps around massive interacting galaxies at the EoR and compare them with theoretical predictions. In Section~\ref{sec:popiii_candidate}, we discuss a Pop III candidate identified around a galaxy system at $z\simeq8$ using less stringent detection criteria. In Section \ref{sec:prospects_for_larger_samples_and_deeper_ifu_observations}, we review the current observational status and discuss the requirements for further progress in detecting and characterizing Pop III stars in the early Universe. We also discuss the possible impact of Pop III binary stars and stripped stars to the observed properties of Pop III clumps in Section \ref{sec:popiii_binary_uncertainties}. We conclude this work with our summary and conclusions in Section \ref{sec:summary-and-conclusions}. 
We adopt the AB magnitude system \citet{oke83}, and we assume a flat $\Lambda$CDM cosmology consistent with the latest results from the Planck Collaboration \citep{planck20}, with $H_0 = 67.4\,\mathrm{km\,s^{-1}\,Mpc^{-1}}$, $\Omega_{\mathrm{m}} = 0.315$, and $\Omega_{\mathrm{b}} = 0.0492$.

\section{Methodology }\label{methodology}

\subsection{Galaxy sample}\label{sec:galaxy_sample}

\begin{table}[t]
\centering
\setlength{\tabcolsep}{3pt}
\renewcommand{\arraystretch}{1.10}
\resizebox{\columnwidth}{!}{%
\begin{tabular}{@{}r r r r l r r r@{}}
\toprule
P\# & RA$_{\rm p}$ & Dec$_{\rm p}$ & V3PA & Galaxies in FoV & $z_{\rm spec}$ & G140M & G395M \\
\midrule
 & deg & deg & deg &  &  & hours & hours \\
\midrule
1 & 3.617200 & -30.425531 & 44.2765 & Gz9p3 & 9.3127 & 4.5 & 5.85 $^\ast$ \\
\midrule
2 & 3.603583 & -30.382153 & 262.8598 & \shortstack[l]{YD1, YD4, YD7,\\ ZD1, s1} & 7.8742 & 3.5 & 4.7 \\
\midrule
3 & 3.606706 & -30.380847 & 263.0922 & \shortstack[l]{ZD3, ZD6,\\ ZD12} & 7.8797 & 3.5 & 5.4 $^\ast$ \\
\midrule
4 & 215.005042 & +52.996500 & 193.2261 & CEERS 3, CEERS 4 & 7.995 & 3.5 & 4.7 \\
\midrule
5 & 214.830741 & +52.887739 & 129.9435 & CEERS 20 & 7.764 & 3.5 & 4.7 \\
\midrule
6 & 215.002604 & +53.007500 & 167.5756 & CEERS 749 & 7.090 & 2.4 & 3.7 \\
\midrule
7 & 214.861354 & +52.875972 & 129.5596 & \shortstack[l]{CEERS 829N,\\ CEERS 829S} & 7.17 & 2.6 & 3.9 \\
\midrule
8 & 215.035208 & +52.890583 & 133.4179 & CEERS 1019 & 8.679 & 4.0 & 5.06 $^{\ast \ast}$ \\
\bottomrule
\end{tabular}%
}
\caption{JWST/NIRSpec IFU pointing (P) centers, orientations, targets, and on-source exposure times for the program GO 7014.For pointings containing multiple galaxies, $z_{\rm spec}$ refers to the spectroscopic redshift of the most massive component.
}
\vspace{-0.3cm}
\tablefoot{Pointing-center right ascension ($\mathrm{RA}_{\rm p}$) and declination ($\mathrm{Dec}_{\rm p}$) are given in decimal degrees in the ICRS reference frame; V3PA is the position angle of the JWST V3 axis in degrees. The listed galaxies fall within each pointing field of view (FoV). Exposure times for the G140M and G395M gratings are in hours. The symbols $\ast$ and $\ast \ast$ indicate G395H observations from other JWST programs, respectively from GTO 4553 (P.I. M.Stiavelli), and from GTO 1262 (P.I. N. Luetzgendorf).}
\label{tab:pointings}
\end{table}

\begin{figure*}[t!]
    \centering
    \includegraphics[angle=0,width=0.93\linewidth,trim={0.cm 1cm 1cm 0.cm},clip]{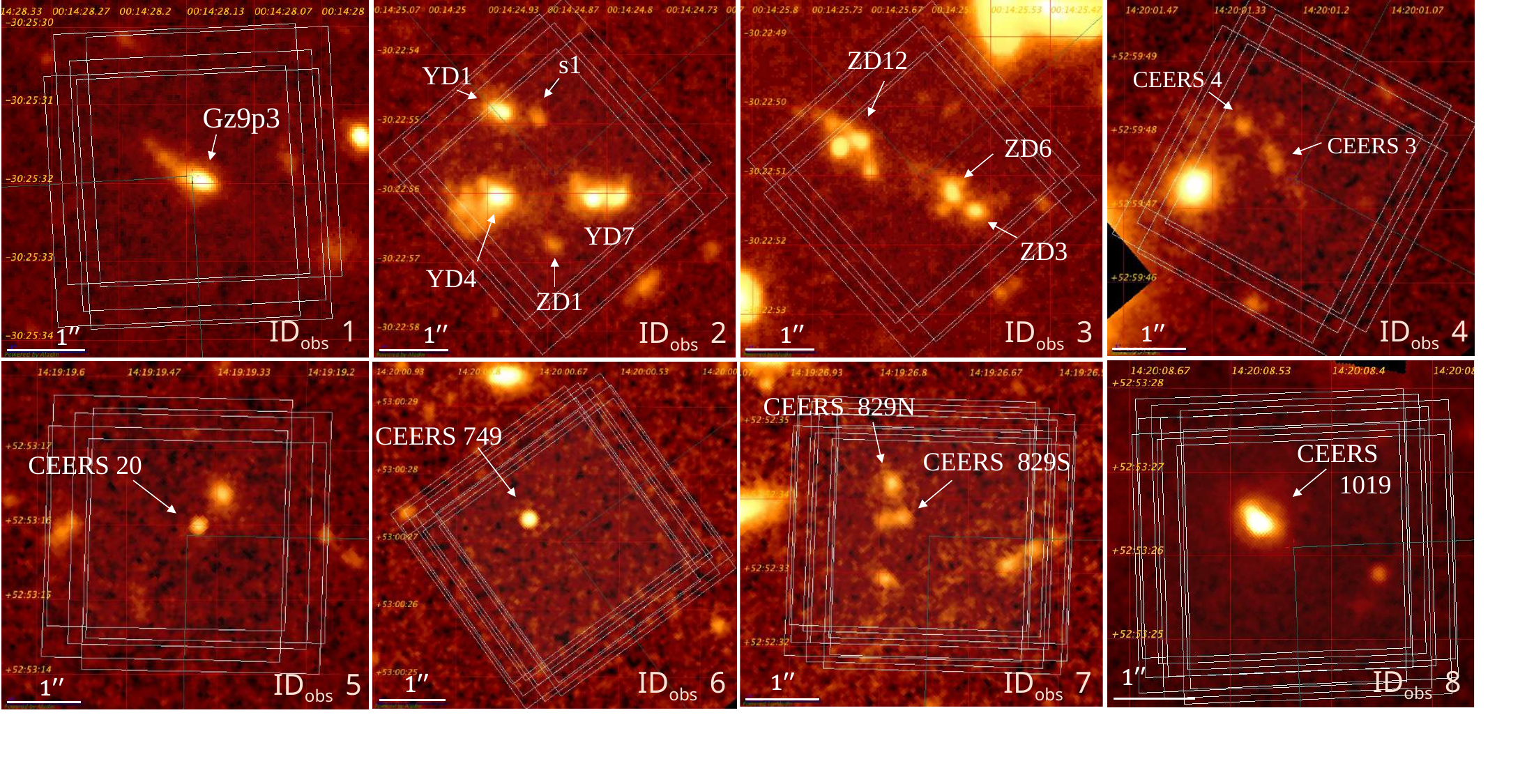}
    \vspace{-0.25cm}
    \caption{We show the field of view targeted by each observation of the program GO 7014. The cutout images are derived through a combination of the F356W and F444W NIRCam bands to increase the sensitivity, as explained in \citet{merlin24}. In each cutout, we specify the names of the galaxies visible in each field. The cyan boxes highlight the IFU field of view for the different dithering exposures, performed following a medium cycling pattern. All images are oriented consistently, with north up and east to the left, and the celestial coordinate grid (the red lines) aligned with the image axes. The observation ID is indicated in the bottom right corner. 
    }\label{fig:cutouts}
\end{figure*}

We consider the parent spectroscopic sample of $230$ galaxies at $z_{\rm spec}\geq4$ assembled by \citet{calabro24} (hereafter C24) from the Early Release Science (ERS) programs CEERS (PI: S. Finkelstein, PID 1345; \citealt{finkelstein25}) and GLASS+DDT$\#$2756 (hereafter simply GLASS) (GLASS PI: T. Treu, PID 1324 \citealt{treu22}, and DDT PI: W. Chen). These surveys have observed two major extragalactic fields, respectively the Extended Groth Strip (EGS) and the region next to the galaxy cluster Abell 2744, covering respectively $90$ arcmin$^2$ and $18$ arcmin$^2$ \citep{finkelstein25,treu22,paris23}. 
Although the GLASS field is located several arcminutes from the center of the Abell 2744 cluster, the sources in this field can still experience mild to moderate gravitational magnification. 
Throughout this work, we thus adopt the magnification factors reported for the GLASS sources by \citet{mascia23}, based on the strong-lensing model of \citet{bergamini23}, and use them to correct the observed line fluxes, stellar masses, and star-formation rates of the galaxies. 

We adopt the official spectroscopic redshifts derived by the survey collaborations, based on the detection of multiple emission lines in their NIRSpec MSA spectra, or the Lyman-$\alpha$ break when available. We refer to the spectroscopic catalogues and survey papers for further details on the redshift measurements \citep{arrabalharo23,mascia24,cox26}. 
The stellar masses, star-formation rates, and rest-frame UV absolute magnitudes at $1500$~\AA\ ($M_{\rm UV}$) are instead derived as in C24 through spectral energy distribution (SED) fitting of the available HST and JWST photometry with the \textsc{cigale} code \citep{boquien19}. More details on the derivation of the main physical properties of all the galaxies are given in the Appendix \ref{app:properties-observed-sample}. 
As discussed in C24, the parent sample is approximately mass-complete at the $90\%$ level down to a stellar mass of $\sim10^{7.8}\,M_\odot$ at $z=5$ and $\sim10^{8.3}\,M_\odot$ at $z=9$.  

From the parent sample, we selected galaxies with spectroscopic redshifts ranging $7 < z_{\rm spec} < 9.4$. 
The upper limit was chosen to retain [O{\sc iii}]$\lambda5007$ within the wavelength coverage of the reddest NIRSpec grating (G395M/F290LP), while the lower limit ensures that Ly$\alpha$ and He{\sc ii}$\lambda1640$ are accessible with the bluer grating (G140M/F100LP). 
We identify $43$ galaxies satisfying these redshift criteria, of which $35$ come from CEERS and $8$ from GLASS.
We then ranked these galaxies by decreasing stellar masses, and selected the most massive systems above a threshold of M$_\ast > 10^9$ M$_\odot$. This selection yielded $8$ galaxies, $5$ in CEERS and $3$ in GLASS, which were observed by the NIRSpec IFU program. The names of the targets and their corresponding observation ID are presented in Table \ref{tab:pointings}. We note that $5$ additional CEERS galaxies satisfying the stellar mass threshold were not considered because they lie outside the available NIRCam imaging footprint required for our morphological and environmental analysis. One further galaxy was excluded because it lies very close to the edge of the NIRCam mosaic. 
For one of our main targets (CEERS 829), the original photometry in 2023 was not correct for a deblending issue with a companion galaxy in the northern part (see Fig. \ref{fig:cutouts}), and the SED fitting with updated photometry places it below the selection threshold at $\sim 10^{8.2}$ M$_\odot$. For this reason, while keeping this galaxy for the general analysis, we exclude it when calculating the fraction of massive galaxies (above the given M$_\star$ threshold) hosting a Pop III clump. 

For each target, Figure~\ref{fig:cutouts} presents a combined F444W+F356W image, obtained with the procedure described by \citet{merlin22} to enhance the visibility of faint structures and neighbouring sources. 
Overall, this sample of massive galaxies shows a variety of different morphologies and environments.
Six of the eight targets show clear or suggestive signatures of interactions or merging activity, with multiple components at the same redshift in the same field-of-view, while two of them appear instead isolated. 
In most cases, the specific names of each galaxy component (as indicated in the figure) have been already assigned in previous works. One exception is the companion galaxy of CEERS 829 in the seventh pointing, which was not present in any previous spectroscopic catalogs. While we confirm its redshift to be very close to the one of the central galaxy, we refer to this object as CEERS 829N, corresponding to the northern component of CEERS 829. Most importantly, all the components indicated in Figure~\ref{fig:cutouts} have independent photometry from the catalog of \citet{merlin24}, which allows us to derive individual stellar masses, M$_{\rm UV}$, and SFRs. 
We provide a more complete description of our targets, including their peculiarities and the main features from previous studies, in the Appendix section \ref{app:properties-observed-sample}.  

\begin{figure*}[t!]
    \centering
    \includegraphics[angle=0,width=0.97\linewidth,trim={0.cm 0cm 0cm 0.cm},clip]{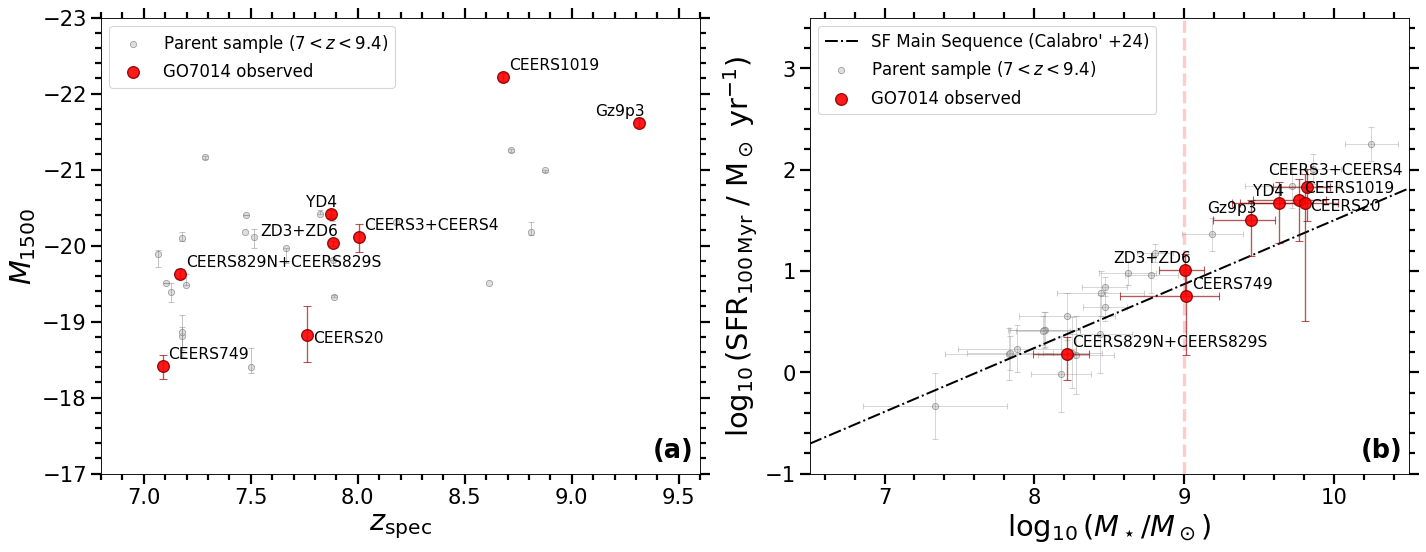}
    \caption{ \textbf{(a):} M$_{\rm UV}$ vs redshift for the parent sample selected in the redshift range $7<z<9.4$ in the CEERS and GLASS fields (empty gray circles), and for the GO7014 targets (red bigger circles). \textbf{(b):} Stellar mass - SFR diagram for the parent sample and for the GO7014 targets (symbols as in panel (a)). The vertical red dashed shaded line highlights our original selection criteria. The black dash-dotted line highlights the star-forming Main Sequence of \citet{calabro24} from spectroscopically selected galaxies in CEERS+GLASS in the redshift range $6<z<10$.}
    \label{fig:Mass_SFR}
\end{figure*}

Figure \ref{fig:Mass_SFR} shows the distribution of the target galaxies and of the parent sample in the $M_{\rm UV}$ - redshift plane (panel a) and in the SFR - stellar mass plane (panel b). In both panels, we consider the most massive galaxy within each IFU pointing. For the closely interacting systems ZD3+ZD6, CEERS3+CEERS4, and CEERS829N+CEERS829S, we sum their stellar masses, UV luminosities, and SFRs.  
In panel (a), we can see that our targets span a range of $M_{\rm UV}$ and redshifts broadly comparable to that probed by the parent sample (gray points), with CEERS 1019 and Gz9p3 in the brighter tail of the $M_{\rm UV}$ distribution. 
In panel (b), they mainly lie in the upper part of the star-forming Main Sequence derived by C24 at the same cosmic epoch. With the exception of CEERS 829, we can thus consider the observed galaxies as representative of the high-mass, actively star-forming population at $7<z<9.4$.

\subsection{NIRSpec-IFU observations}\label{sec:observations}

We obtained JWST/NIRSpec integral-field spectroscopy (IFU) observations of our $8$ targets as part of the Cycle 4 General Observer (GO) programme 7014 (PI: A. Calabrò). The observations were carried out between November 7 2025 and July 19 2026. They were performed using the medium-resolution G140M/F100LP and G395M/F290LP grating/filter combinations. The former configuration covers approximately $0.97$-$1.89$ $\mu$m, while the latter covers $2.87$-$5.27$ $\mu$m, with a nominal resolving power of $R\sim1200$ in both cases. The two settings provide access to all the brightest emission lines in the rest-frame ultraviolet (UV) and optical over the redshift range of our sample. This setup was designed to optimize the search for candidate Population III stellar clumps through the simultaneous coverage of the \HeII $1640$\AA\ line emission in the UV and the H$\gamma$ and H$\beta$ lines in the optical. The medium resolution was chosen to fully deblend the \HeII from the OIII]$1661$-$1666$\AA\ doublet, and H$\gamma$ from [OIII]$4363$\AA, while also being able to identify broad permitted lines indicative of AGN activity. 

The exposure times were adjusted as a function of redshift to obtain comparable sensitivity across the sample, also taking into account the modest lensing magnification for the three sources in the GLASS field. 
To fulfil this objective, the program was completed with a total exposure time on-source of $48.7$ hours ($62.8$ including overheads). 
The observations employed a NRSIRS2 read out pattern and a medium cycling dither strategy with a number of dither positions varying between $5$ and $9$ to reach the desired exposure time. This strategy is known to improve the spatial and spectral sampling while retaining a region of approximately $2.8^{\prime\prime}\times2.8^{\prime\prime}$ with complete exposure coverage. 
We required no fixed position-angle constraints, no background observations, and no dedicated target-acquisition exposures, as the targets are located in fields with accurate astrometric reference sources and well-characterized NIRCam imaging. 
In Table \ref{tab:pointings} we specify for each pointing number (P\#), the RA and DEC coordinates of its center, the position angle, and the exposure time on-source for each spectral configuration (G140M/F100LP or G395M/F290LP). We also include the names of the galaxies observed within the same field-of-view. As shown in Fig. \ref{fig:cutouts}, the observed targets fall within each scheduled pointing's dither. 

We note that in our program we did not require observations with the redder grating for three targets, as IFU data with higher or comparable depth and resolution are available from programs accepted in previous cycles. In particular, for Gz9p3 and ZD3+ZD6, we used the observations obtained with the high-resolution G395H/F290LP grating/filter configuration from the Guaranteed Time Observations (GTO) program $\#$ $4553$ (P.I. M. Stiavelli). These were carried out, respectively for the two galaxies, on June 13, 2025 with an exposure time of $5.85$ hours, and October 27, 2024, with an exposure time of $5.4$ hours. 
Moreover, we also checked the high resolution (G395H/F290LP) IFU observations available for the galaxy system YD4+YD7 from the GO1 program $\# 1840$ (P.I. J. \'{A}lvarez-M\'{a}rquez, performed on December 16, 2022), even though they are significantly shallower (t$_{\rm exp}=1.23 $h) than the G395M/F290LP data taken with our program. 
Finally, for CEERS 1019, we used the NIRSpec-IFU observations taken on June 25, 2023 from the GTO program $\# 1262$ (P.I. N. Luetzgendorf) dubbed GA-NIFS1 (Galaxy Assembly with NIRSpec IFS), which consists of $10.05$ hours of exposure time in the high resolution grating G395H/F290LP. These complementary data were reduced using the same procedure adopted for our main program. 

\subsection{Data reduction}\label{sec:data_reduction}

The raw NIRSpec observations were retrieved from the Mikulski Archive for Space Telescopes (MAST) and reduced with version 1.19.1 of the JWST Science Calibration Pipeline, adopting the CRDS reference context \texttt{jwst\_1413.pmap}. We followed the standard three-stage processing scheme, from detector-level calibration to the construction of the final IFU datacubes, complemented by a number of additional procedures designed to improve the quality of the reduced data \citep[see][]{perna23}.

The first stage, `\texttt{calwebb\_detector1}', corrects the raw detector ramps for instrumental and detector-related effects and performs the ramp fitting to produce two-dimensional count-rate images. In addition to the standard pipeline processing, we corrected the data for the low-frequency 1/f noise. 
The stage 1 products were then passed to \texttt{calwebb\_spec2}, where the individual exposures were spectroscopically calibrated, including the assignment of the wavelength and spatial WCS, the relevant flat-field and radiometric corrections, and accounting for wavelength- and position-dependent throughput effects. 
We visually inspected the calibrated exposures and manually masked in the 2D detector images the regions affected by residual cosmic rays, persistence, and failed open shutters in the MSA mask.

The individual calibrated exposures were subsequently combined in `\texttt{calwebb\_spec3}` to reconstruct the three-dimensional IFU datacubes. We used drizzle weighting and a spatial sampling of 0.05$^{\prime\prime}$ per spaxel. 
In the third stage we applied an additional outlier-rejection procedure to ridentify detector pixels showing anomalous behaviour relative to their local neighbours. In detail, the method compares the signal of each pixel with that of adjacent pixels on the detector and identifies pixels with unusually large deviations relative to the local spatial distribution. We adopted a $5\times5$ pixel median-filter kernel to estimate the local background distribution and used the 98th percentile as the threshold for identifying outliers. The flagged pixels were subsequently excluded from the final data products.

We collapsed the final cubes along the spectral direction to identify the main sources in the field of view. Similarly, we produced pseudo broad-band images by collapsing the cubes within the wavelength ranges of the NIRCam F115W and F150W filters for the G140M grating, and of F356W and F444W filters for the G395M grating. 
The background emission was estimated by calculating for each spectral channel the median flux (after a $3\sigma$ clipping) among source-free spaxels within the field of view, and finally subtracted from the science cube. 
Finally, because the uncertainties propagated by the standard pipeline can underestimate the true error, we have recalibrated the final error cube to reproduce the noise estimated empirically in regions free from source emission.

\subsection{Derivation of emission line maps and clump identification}\label{sec:clump_detection}

We started from fully reduced, calibrated and background-subtracted data cubes. 
We first collapsed the cubes along the wavelength direction for a double purpose. First, from the collapsed cubes we visually identified very noisy regions at their edges. These are regions where the effective integration time is lower compared to the inner part, and where the artifacts of the reduction are more numerous and harder to mask. We then removed these manually selected edges from the entire cubes, yielding an effective area of $\sim 2.8 \arcsec \times 2.8 \arcsec $ (on average) usable for the scientific analysis. We note that all the targeted galaxies listed in Table \ref{tab:pointings} fall within this smaller effective area.
Secondly, we used the collapsed cubes to identify the main sources in the field of view. For each of them, we extracted the 1D spectrum in each grating and measured the spectroscopic redshift by fitting the available optical and UV emission lines. The redshifts of all the sources in the FoV are reported in Table \ref{tab:table1_sfr} in the Appendix \ref{app:properties-observed-sample}. We note that, where both UV and optical lines are detected, they yield consistent redshifts, supporting the reliability of the wavelength calibration in both gratings. 

From the smaller cubes, we built emission line maps for all the lines that can be useful to identify Pop III clumps, namely $\Lya$ and \HeII $1640$ \AA\ in the rest-frame UV, \Hbeta and \OIII $5007$ \AA\ in the rest-frame optical. 
An emission line map was derived using the following procedure. We first made a continuum-subtracted cube, with the continuum estimated for each spaxel through a linear interpolation between two windows at $-2000$ and $+2000$ km/s from the central channel and a width of $2000$ km/s, excluding from both windows any wavelengths where we expect an overlap with emission lines from galaxies in the field.
We then summed the flux in each spaxel within a spectral window of $500$ km/s, which is approximately double the spectral resolution of the G140M and G395M gratings. The error of each map was computed from the noise extension of the cube, propagating the errors over the same spectral window. We also checked that the average error is consistent with the standard deviation of the fluxes estimated in random, source-free boxes of each map.

We explored different velocities around $z_{spec}$ of the main galaxy of each observation, from $-1500$ to $+1500$ km/s, in steps of $250$ km/s. The range of $\pm 1500$ km/s is larger than the expected velocities of infalling gas in massive halos at $z>6$ ($\leq 500$ km/s, \citealt{barkana04,greif08}) and covers about $3 \sigma$ of the line-of-sight velocity dispersion of satellites in high-redshift groups ($\sim 300$-$700$ km/s, e.g. \citealt{toshikawa20}). Therefore, this range comfortably covers all the plausible cases. The step of $250$ km/s was instead chosen to optimize the detectability of a line in case it falls exactly at a multiple of $\pm 500$ km/s from the main redshift. 
This gives $13$ maps per line for each galaxy, totalling $104$ maps to analyze. We note that the derived maps are not completely independent: an emission line detected in one map can contribute and potentially be detected (depending on its width and total flux) in the two spectrally contiguous maps, although at lower S/N. 

We also remark that the final G140M and G395M cubes can have small spatial offsets, because they come from different exposures. In some cases, G395H data come from a different program, with a different pointing center and PA. To compare the position of the clumps in the two gratings, we reprojected the red-grating cubes (including H$\beta$ and [OIII]) onto the WCS of the blue-grating cubes (including Ly$\alpha$ and HeII), using the \textsc{reproject} function of the SpectralCube Python package. This reprojection automatically applies to all the emission line maps derived from the redder grating cube. With this procedure we obtain simultaneous coverage of the same field of view with both gratings for all the galaxies, with the exception of CEERS 1019, where small regions of G140M are not covered by the G395H grating taken from another program.

To identify clumps, we adopted a spatially coherent detection approach, inspired by recent source-finding algorithms \citep{mary20,westmeier21}, in which clumps are identified through a region-growing procedure starting from a bright seed spaxel detected at high signal-to-noise ratio (S/N).
In detail, our main detection algorithm consists in the following steps. We first identify spaxels within the entire map with a S/N$_{\rm peak}$ $>4$. Around these peaks, we further require at least 4-connected spaxels (including the peak) in G140M, or 5-connected spaxels in G395M, with a S/N $>1.5$ above the background, and a total S/N of the clump (corrected for noise correlation among contiguous spaxels) of S/N$_{\rm tot}$ $>5$. These requirements were chosen based on simulations of artificial clumps with different intrinsic fluxes injected in the observed cubes in random field positions, and they represent the best compromise between completeness and purity of the recovered fraction of real clumps. 
However, we will also adopt in the analysis a less restrictive detection requirement, with S/N$_{\rm peak}$ $>3$ and S/N$_{\rm tot}$ $>4$. We describe more in detail the simulations, the clump detection procedure, and the correction of the total S/N for correlated noise in the Appendix \ref{app:detection_procedure}.

\subsection{Cosmological simulations and theoretical framework}
\label{sub:quantitative_predictions_from_cosmological_simulations}

A growing body of theoretical work has investigated the persistence of Pop III star formation across cosmic time, exploring how chemical enrichment, radiative feedback, and environmental conditions regulate the survival of pristine star-forming gas \citep[e.g.,][]{tornatore07,jaacks18,sarmento18,sarmento19,venditti23}. Nevertheless, translating these predictions into meaningful observational constraints remains challenging, since many models primarily address the global evolution of primordial star formation or the physical processes governing individual star-forming regions, rather than the statistical incidence of Pop III clumps in different galaxy environments. Interpreting our observations, particularly in the absence of robust detections, therefore requires a quantitative framework capable of predicting not only the abundance of Pop III populations, but also their occurrence as a function of host galaxy mass, and their spatial distribution within the host galaxy halos.

To this end, we adopt the cosmological hydrodynamical simulations performed with the smoothed-particle hydrodynamics code \texttt{dustyGadget} \citep{graziani20}, whose implementation incorporates the coupled evolution of star formation, chemical enrichment, and dust production and processing within a common cosmological framework. A distinguishing strength of these simulations lies in their combination of relatively large cosmological volumes, which provide the statistical leverage needed to sample rare, massive systems, with an explicit treatment of the transition between primordial and metal-enriched stellar populations. Furthermore, their predictions have been extensively confronted with observations of high-redshift galaxies, showing broad consistency with the evolution of the cosmic star formation rate and stellar mass densities, and with fundamental galaxy scaling relations, also in light of early JWST results \citep{dicesare23}. 
Their ability to follow Pop III star formation across a statistically significant population of galaxies makes them particularly well suited to our investigation. Indeed, the analyses of \citet{venditti23,venditti24} provide predictions for the incidence and spatial distribution of Pop III stars around massive galaxies during the epoch of reionization, which we adopt as the theoretical benchmark for interpreting our observational constraints.

Specifically, we consider the suite of six statistically independent cosmological realizations described by \citet{graziani20,dicesare23}, each spanning a comoving volume of $(50\,h^{-1}\,\mathrm{cMpc})^3$ and containing $2\times672^3$ dark matter and gas particles, with respective mass resolutions of $3.53\times10^7\,h^{-1}\,M_\odot$ and $5.56\times10^6\,h^{-1}\,M_\odot$. The simulations follow the assembly and evolution of cosmic structures from $z\simeq100$ to $z\simeq4$, adopting a flat $\Lambda$CDM cosmology with $h=0.6774$. Star formation is implemented through a subgrid prescription in which stellar particles, each representing an unresolved stellar population with a mass of approximately $2\times10^6\,M_\odot$, are assigned to either the Pop III or Pop II/I regime according to the metallicity of their progenitor gas. The transition is set by a critical metallicity of $Z_{\rm crit}=10^{-4}\,Z_\odot$, below which stars form according to a Salpeter initial mass function (IMF) extending over $100$-$500\,M_\odot$, whereas metal-enriched populations follow a Salpeter IMF spanning $0.1$-$100\,M_\odot$. Under the adopted top-heavy Pop III IMF, the characteristic stellar lifetime is approximately $3$ Myr, defining the age interval over which Pop III stellar particles are considered to remain alive \citep{venditti23}. In post-processing, to account for the unresolved efficiency of primordial star formation, the subsequent nebular-emission modelling of \citet{venditti26} introduces an efficiency factor $\eta_{\rm III}=0.3$, reducing the effective Pop III stellar mass associated with each particle to $\sim6\times10^5\,M_\odot$. These prescriptions, together with the treatment of stellar feedback and the enrichment of the surrounding gas, provide the basis for predicting the occurrence of Pop III populations in massive galaxy environments.

\section{Results and discussion}\label{sec:results}

\subsection{Systematic search for Pop III clumps from emission line maps }\label{sec:search-for-popIII-clumps}

\begin{table*}[t]
\centering
\caption{One-sided Gehrels confidence limits (at $1$, $2$, and $3 \sigma$) for non detections of Pop III clump candidates in seven massive-galaxy IFU environments (91 spectral maps explored for each target). In the second column, $\mu_{\rm P}^{\rm UL}$ is the upper limit on the total number of Pop III clumps estimated observationally from our sample. In the third column, $f_{\rm host}^{\rm UL}$ indicates the upper limit on the fraction of massive galaxies (M$_\star$ $>10^9$ M$_\odot$) hosting a bright ($L_{1640}>L_{\rm lim}$) Pop III clump in their halo at $7<z<9.5$. In the fourth and fifth columns, $n_{\rm III,host}^{\rm bright,UL}$ represent the upper limit on the number density of Pop III clumps in massive galaxies halos, calculated at the representative redshift $z=8$ assuming the SMF from \citet{weibel24} and \citet{harvey25}, respectively. The last two columns indicate the upper limit on the cosmic star-formation rate density of bright Pop III stars in massive hosts for the two SMFs, using a Salpeter IMF with mass range [50-500] M$_\odot$.}
\label{tab:gehrels_limits}
\begin{tabular}{ccccccc}
\toprule
$\sigma$ & $\mu_{\rm P}^{\rm UL}$ & $f_{\rm host}^{\rm UL}$ & $n_{\rm Pop III}^{\rm bright,UL,W24}$ & $n_{\rm Pop III}^{\rm bright,UL,H25}$ & $\rho_{\rm SFR,III}^{\rm bright,massive,UL}$($z\simeq8$, W24) & $\rho_{\rm SFR,III}^{\rm bright,massive,UL}$($z\simeq8$, H25) \\
\midrule
 & & & cMpc$^{-3}$ & cMpc$^{-3}$ & $M_\odot\,\mathrm{yr^{-1}\,cMpc^{-3}}$ & $M_\odot\,\mathrm{yr^{-1}\,cMpc^{-3}}$ \\
\midrule
1 & 1.84 & 0.23 & 3.4 $\times 10^{-5}$ & 1.18 $\times 10^{-5}$ & $3.3 \times 10^{-5}$ & $1.16 \times 10^{-5}$ \\
2 & 3.78 & 0.42 & 7.0 $\times 10^{-5}$ & 2.4 $\times 10^{-5}$ & $6.8 \times 10^{-5}$ & $2.4 \times 10^{-5}$ \\
3 & 6.61 & 0.61 & 1.2 $\times 10^{-4}$ & 4.2 $\times 10^{-5}$ & $1.2 \times 10^{-4}$ & $4.2 \times 10^{-5}$ \\
\bottomrule
\end{tabular}
\end{table*}

We applied the clump identification procedure described in Section \ref{sec:clump_detection} to all narrow-band emission-line maps of the eight targets, retaining the segmentation maps and contours of the detected clumps for visual inspection. Our primary criterion for identifying Pop III clump candidates is the detection of a \HeII-emitting clump (possibly accompanied by $\Lya$ emission), for which an \Hbeta counterpart is detected in the emission line map (integrated over $500$ km s$^-1$) corresponding to the same velocity offset from the systemic redshift ($z_{sys}$) of the host galaxy, and with the corresponding clumps spatially overlapping with an emission peak located within $0.2 \arcsec$ of the \HeII peak. 

Under our default detection criterion, we find eight \HeII clumps in the complete sample. None, however, shows a spatially coincident $\Lya$ or \Hbeta detection (within $0.2 \arcsec$) at a consistent velocity offset from the main galaxy, as expected from a true Pop III clump. The total number of eight observed HeII clumps is instead consistent with the number of spurious detections expected in G140M for the same detection criterion ($\sim 9$), according to our simulations (see Section \ref{app:background_statistics} in the Appendix). All of these detections are thus compatible with being spurious. Moreover, from visual inspection, two of them lie at the border of the field of view, and other two are clear unmasked residual artifacts, further supporting the spurious interpretation. 

We can better understand the nature of these \HeII detections with the following argument. 
The red grating observations reach deeper emission line flux limits than those for the blue grating, with upper limits of $8 \times 10^{-19}$ erg/s/cm$^2$ for \HeII and $2 \times 10^{-19}$ erg/s/cm$^2$ for \Hbeta as estimated from the same simulations described in Section \ref{app:detection_procedure}. 
For a clump detected only in the \HeII map, the upper limit on the \Hbeta flux would imply a \HeII/\Hbeta ratio $>4$. Based on the photoionization models of \citet{nakajima22} and \citet{rusta26}, we conservatively adopt \HeII/H$\gamma \simeq 3$ as an extreme Pop III line ratio. Assuming Case B recombination and negligible dust attenuation, as expected in pristine environments, this implies $F_{\rm HeII} \leq 1.4\,F_{\rm H\beta}$. Therefore, even under extreme Pop III conditions, \HeII is not expected to be substantially brighter than \Hbeta. Ratios as high as those inferred here are also inconsistent with other plausible ionizing sources, such as AGNs, very massive stars, or X-ray binaries \citep{nakajima22}.
A spurious \HeII detection remains thus the most likely interpretation without a corresponding \Hbeta detection.
From these observational results, in the following subsections we derive upper limits on the abundance and star-formation of Pop III clumps forming around massive galaxies at $7<z<9.5$.

\subsection{Upper limits on the fraction of massive galaxies hosting observable Pop III clumps }\label{sec:fraction-massive-galaxies-hosting-popIII}

The absence of robust Pop III detections can be translated into meaningful constraints on their occurrence only after establishing which primordial stellar populations would have been sufficiently luminous to be identified by our survey. Based on the simulations described in Section~\ref{app:detection_procedure}, our fiducial detection criteria yield a representative He\,\textsc{ii} $\lambda1640$ luminosity threshold of $L_{\rm lim}=3.8\times10^{41}\,\mathrm{erg\,s^{-1}}$ at $80\%$ completeness for the less restrictive detection criterion, which is the deepest level that we can safely probe. Crucially, this limit does not imply a uniform sensitivity to all Pop III stellar populations, whose nebular He\,\textsc{ii} emission is expected to evolve rapidly with age. Indeed, the exceptionally hard ionizing spectra responsible for strong He\,\textsc{ii} emission are sustained predominantly by the most massive, short-lived stars, whose progressive disappearance causes a pronounced decline in the production of He$^+$-ionizing photons \citep{schaerer03}. Quantitatively, the radiation-hydrodynamical simulations in \citet{katz23} show that, in most of their simulated halos, the He\,\textsc{ii} $\lambda1640$ luminosity fades by nearly two orders of magnitude within $5$ Myr of Pop III star formation, relative to its maximum value, generally declining more rapidly than the hydrogen Balmer emission. The duration of this luminous phase is nevertheless sensitive to the adopted IMF, stellar spectra, and star-formation history, with less top-heavy populations or delayed star-formation episodes potentially sustaining the emission for longer.

To assess the implications of this evolution for our survey, we consider the recent age-dependent spectral and photoionization calculations of \citet{venditti26}, which extend the earlier analytical predictions of \citet{venditti24} by explicitly modelling the nebular emission of Pop III stellar populations at different evolutionary stages. We adopt their reference prescription for an instantaneous burst of metal-free stars ($Z_\star=0$) with no mass loss, following a Salpeter IMF over $50$-$500\,M_\odot$ (i.e., a slightly wider range than in the original \texttt{dustygadget} simulations), and embedded in a pristine, dust-free nebula, with the effective Pop III stellar mass normalization described in Section~\ref{sub:quantitative_predictions_from_cosmological_simulations}. Under these assumptions, the predicted He\,\textsc{ii} luminosity decreases by more than $\sim2$ orders of magnitude within the first $3$ Myr. Consequently, the luminosity regime accessible to our observations is expected to be dominated by very young Pop III populations, with ages of approximately $< 1$ Myr. A more top-heavy IMF, or a \HeII emissivity that further enhances the contribution of the most massive stars at early times, could yield a higher \HeII luminosity peak, but more rapidly decreasing as these stars disappear, limiting the odds of detecting this early evolutionary phase.
The upper limits derived in this paper must therefore be interpreted as constraints on the incidence of sufficiently luminous, very young Pop III clumps, rather than the overall, broader population of primordial stars
\footnote{We note that deeper NIRSpec/IFU observations of Hebe have revised its luminosity downwards by $\sim 1$ order of magnitude to $\sim8.5\times10^{40}\,\mathrm{erg\,s^{-1}}$ \citep{maiolino26}, well below our survey sensitivity. Although the initial design of the survey expected to find Hebe-like clumps, we effectively probe a substantially brighter and younger population than Hebe, more resembling other \HeII-bright Pop III candidates discovered between $z=3$ and $z=8$.}.

We can now estimate an upper limit on the fraction of massive galaxies (M$_\star$ $>10^9$ M$_\odot$) that host a bright, young Pop III clump in their environment, within an approximate projected radius of $\sim7.5$ kpc from the central galaxy (accessible with the IFU). 
We denote this fraction as $f_{\rm host}(>L_{\rm lim})$. 
Using the small number statistics of \citealt{gehrels86}, the zero-success binomial upper limit on $f_{\rm host}(>L_{\rm lim})$ can be written as :
\begin{equation}
 f_{\rm host}^{\rm UL}({\cal C})=
 \min\left[1,1-(1-{\cal C})^{1/N_{\rm gal}}\right],
 \label{eq:hostfrac}
\end{equation}
where N$_{\rm gal}$ is the number of independent observations (in our case the environment of $7$ selected massive galaxies with M$_\star$ $>10^9$ M$_\odot$ in the CEERS and GLASS fields), while ${\cal C}$ is the one-sided, Gaussian-equivalent confidence levels ${\cal C}=0.84134$, $0.97725$, and $0.99865$, respectively for $1$, $2$, and $3\sigma$. For zero detections in seven galaxies, equation~\eqref{eq:hostfrac} yields $f_{\rm host}^{\rm UL}=(0.231,0.418,0.611)$ at $1$, $2$, and $3\sigma$, as summarized in Table \ref{tab:gehrels_limits}. 

The observational upper limits can be placed in a broader theoretical context by comparing them with the predictions of the \texttt{dustyGadget} cosmological simulations presented in Section~\ref{sub:quantitative_predictions_from_cosmological_simulations} \citep{venditti23,venditti24}. 
We adopt $z\simeq 8$ as a representative redshift, as it is close to the mean redshift of the observed sample. Considering all six simulated cosmological realizations at this redshift, we identify three Pop III clumps (among $11$) associated with a total of 62 massive galaxies ($M_\star>10^9\,M_\odot$) that satisfy our approximate observability criteria. 
These numbers translate into a nominal Pop III host fraction of $f_{\rm host,sim}\simeq4.8\%$, with a $1\sigma$ confidence interval spanning $2.2$-$9.5\%$ when accounting for the small-number Poisson uncertainties of \citet{gehrels86}.

Our observational $1\sigma$ upper limit of $f_{\rm host}^{\rm UL}\simeq23\%$ lies above the prediction from simulations, indicating that the absence of detections in our sample is fully consistent with the theoretical expectations. Indeed, if each massive galaxy independently hosts an observable Pop III clump with a probability of $p=0.048$, the likelihood of obtaining zero detections among our seven targets, assuming binomial statistics, is $P(0)=(1-p)^7\simeq70.7\%$, whereas the probability of identifying at least one such system is only $\simeq29.3\%$. Thus, rather than challenging the predicted number of Pop III clumps in massive galaxy environments, our non-detection at the present level of sensitivity and sample size reflects the rarity of Pop III stellar systems satisfying the adopted observability criteria. We will further discuss in Section \ref{sec:prospects_for_larger_samples_and_deeper_ifu_observations} possible survey improvements to detect this rare stellar population.  

\subsection{Number density limits of Pop III clumps around massive galaxies}\label{sec:popiii-density}

\begin{figure}[t]
\centering
\includegraphics[angle=0,width=0.9\linewidth,trim={18.5cm 0cm 0cm 0.cm},clip]{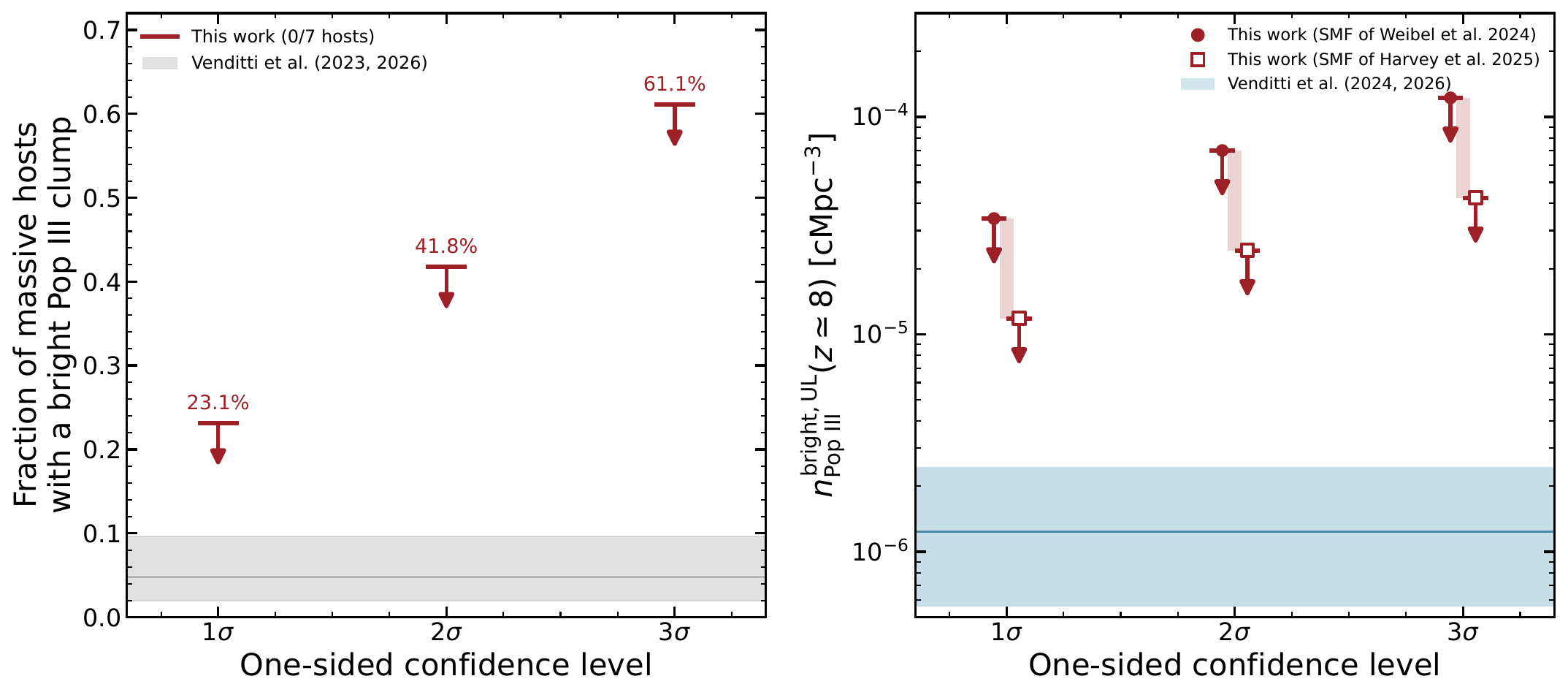}
\caption{Observational number-density limits of young, He\,\textsc{ii}-bright Pop III clumps in the halo (within $7.5$ physical kpc) of massive galaxies (M$_\star > 10^9$ M$_\odot$) at $z\simeq8$, based on non-detections in a sample of $7$ massive galaxies and assuming the galaxy stellar-mass functions of \citet{weibel24,harvey25}. The theoretical prediction from \texttt{dustyGadget} simulations using all the six simulated volumes at $z\simeq8$ is $n_{\rm III,sim}^{\rm young,near}=1.24^{+1.21}_{-0.68}\times10^{-6}\,\mathrm{cMpc}^{-3}$, and shown as a horizontal blue line with the shaded region encompassing the $\pm 1 \sigma$ uncertainty.}
\label{fig:popiii_upper_limits}
\end{figure}

We now estimate an upper limit on the number density of Pop III clumps. For this purpose, we convert the upper limit of the number of bright Pop~III clumps associated with massive hosts into a cosmic number density $n_{\rm III,host}^{\rm bright,UL}$, using the stellar mass function (SMF) estimated in the same fields and at the same epoch of this study. 
Below we describe this approach in a quantitative way.

The number density at a given redshift $z$ can be written as :
\begin{equation}
 n_{\rm III,host}^{\rm bright,UL}(z) = 
 n_{\rm massive}(z)\,\frac{\mu_{\rm P}^{\rm UL}}{N_{\rm gal}}.
 \label{eq:clump_density_ul}
\end{equation}
In this equation, $\mu_{\rm P}^{\rm UL}$ is the \emph{one-sided} Poisson upper limit on the number of Pop III clumps from our survey, $\mu_{\rm P}^{\rm UL}({\cal C})=-\ln(1-{\cal C})=\{1.841,\ 3.783,\ 6.608\}_{1,2,3\sigma}$. Dividing this quantity by the number of host massive galaxies explored ($N_{\rm gal} = 7$), we obtain the corresponding upper limits on the mean number of Pop III clumps per host ($\langle N_{\rm III,bright}\rangle_{\rm host}^{\rm UL}$) as : 
\begin{equation}
 \langle N_{\rm III,bright}\rangle_{\rm host}^{\rm UL}
 =\frac{\mu_{\rm P}^{\rm UL}}{N_{\rm gal}}
 =\{0.263,\ 0.540,\ 0.944\}_{1,2,3\sigma}.
 \label{eq:clump_per_host}
\end{equation}
Finally, we need to multiply this quantity by the cosmic number density of massive galaxies at redshift $z$ ($n_{\rm massive}(z)$), estimated by integrating the galaxy stellar mass function $\Phi$ above M$_\star$ of $10^9$ M$_\odot$ as :
\begin{equation}
 n_{\rm massive}(z)=\int_{9}^{\infty}\Phi (\log_{10} M_\star,z)\,d\log_{10} M_\star,
 \label{eq:host_smf}
\end{equation}
with $M_\star$ in solar masses. 

At redshift $8$, adopting the stellar mass function $\Phi$ estimated by \citet{weibel24} from the CEERS, PRIMER, and JADES surveys as $n_{\rm massive}(z=8,W24)= 1.296 \times10^{-4}\,\mathrm{cMpc^{-3}}$, we obtain $n_{\rm III,host}^{\rm bright,UL} = \{3.4, 7.0, \rm{and}\ 12.0\} \times10^{-5}\,\mathrm{cMpc^{-3}}$, respectively at $\{1, 2, \rm{and}\ 3 \sigma\}$. 
Using a larger sky coverage, \citet{harvey25} derived slightly different Schechter best-fit parameters of the SMF, yielding a factor of $\sim 3$ lower abundance of galaxies per cosmic volume, with $n_{\rm massive}(z=8,H25)= 4.497 \times10^{-5}\,\mathrm{cMpc^{-3}}$. Using this alternative finding yields :
\begin{equation}
n_{\rm III,host}^{\rm bright,UL}(z=8, H25) = \{1.18,\ 2.4,\ 4.2\}_{1,2,3\sigma}\times10^{-5}\,\mathrm{cMpc^{-3}},
 \label{eq:final_number_density_popIII}
\end{equation}
as shown in Fig. \ref{fig:popiii_upper_limits}.
This suggests that cosmic variance might play an important role, especially when considering a limited number of surveys. Hereafter, we consider as a reference the number density obtained with the SMF of \citet{harvey25}, since this study might be less affected by cosmic variance. However, as a caution note, we remark that these alternative estimations are affected by modelling and selection differences in addition to sample variance.
Moreover, in applying Equation \ref{eq:clump_density_ul}, we are assuming that the mean number of detectable clumps around the seven massive targets is representative of galaxies with $M_\star>10^9\,M_\odot$ not only in the parent population, which should be satisfied by construction of the sample, but in all the fields.  

We can compare the derived values to the theoretical expectations of \texttt{dustygadget} simulations. In this case, it is straightforward to derive the predicted number densities by dividing the total number of Pop III clumps that would be observable with our survey by the total cosmological volume of $2.413\times10^6\,\mathrm{cMpc}^3$ probed by the six Universes at redshift $\simeq 8$. This calculation yields $n_{\rm PopIII} = 1.24^{+1.21}_{-0.68} \times 10^{-6}\,\mathrm{cMpc}^{-3}$, where the asymmetric $1\sigma$ Poisson uncertainties follow \citet{gehrels86} (see Fig. \ref{fig:popiii_upper_limits}).  
Our observational results lie well above the number densities expected from simulations for very young and bright Pop III clumps by approximately an order of magnitude. Consequently, a null detection is consistent with the most recent theoretical expectations, but the observationally derived upper limits do not yet constrain the relevant number densities tightly.

\subsection{Model-dependent upper limits on the bright Pop III star-formation rate density}
\label{sec:popiii-sfrd}

\begin{figure}[t]
\centering
\includegraphics[width=\columnwidth]{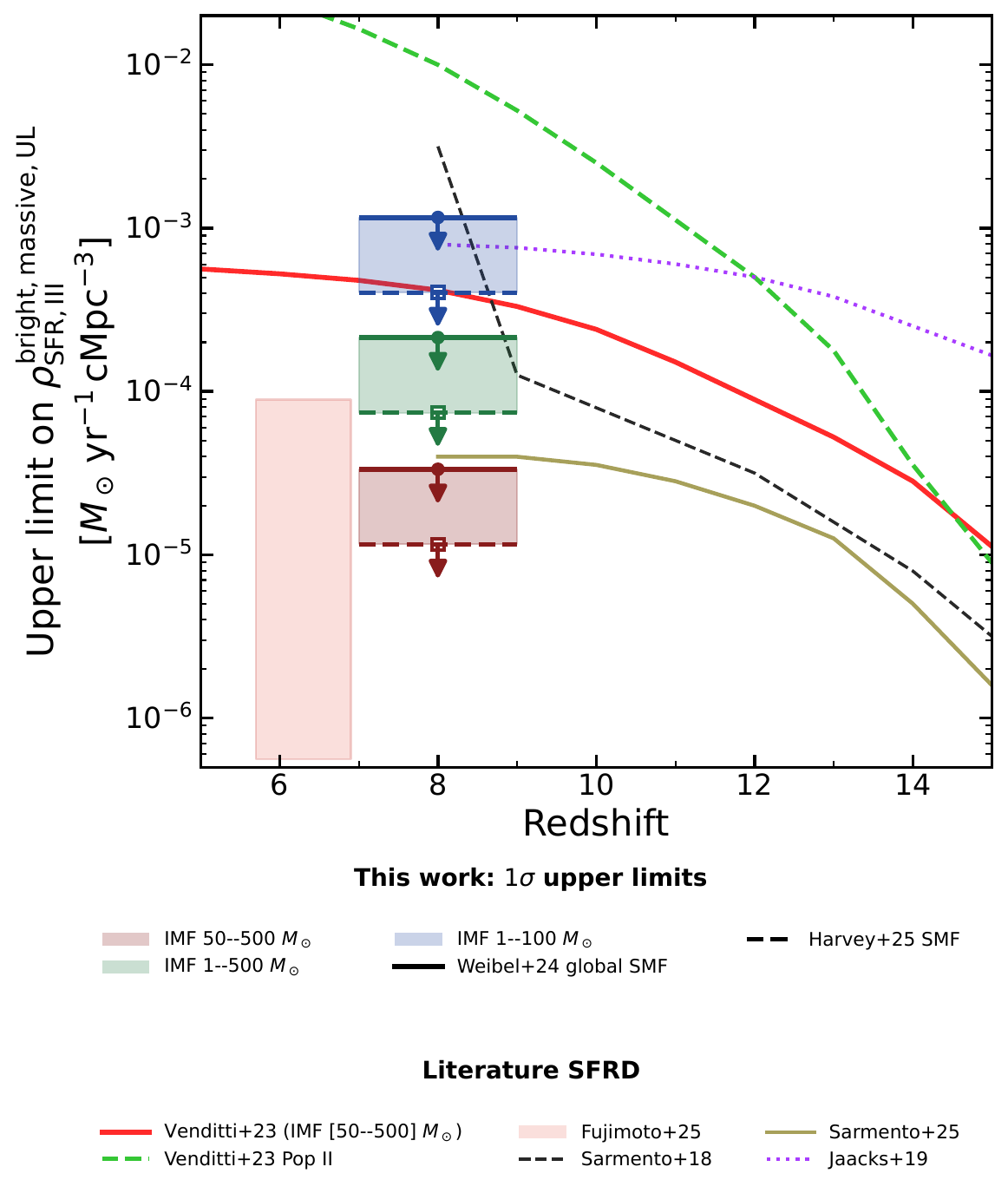}
\caption{One-sided $1\sigma$ upper limits on $\rho_{\rm SFR,III}^{\rm bright,massive,UL}$, the comoving star-formation rate density (SFRD) associated with bright Pop~III clumps in massive ($M_\star>10^9\,M_\odot$) galaxy environments. Since the inferred mean number of bright Pop~III clumps per host is constrained from the full sample, the SFRD is derived at a representative redshift $z\simeq8$, close to the mean redshift of the sample. For each assumed Pop~III IMF, the shaded horizontal band spans the range obtained when adopting the SMF of \citet{weibel24} (solid upper boundary) or the multi-field SMF of \citet{harvey25} (dashed lower boundary). Comparison curves show the Pop~III SFRD predicted by \citet{venditti23} (dustyGadget, SPH, red solid curve for the [50-500]~$M_\odot$ IMF), the corresponding Pop~II SFRD from the same work (green dashed), the Pop~III tracks of \citet{jaacks19} (GIZMO, MFM), \citet{sarmento18} (RAMSES, AMR), and \citet{sarmento25} (RAMSES-RT, AMR). The red shaded region is an observational constraint by \citet{fujimoto25}, even though it was derived with a very poor statistics.
}
\label{fig:popiii-sfrd}
\end{figure}

In this section we constrain the contribution of bright and young 
Pop III clumps in massive galaxy halos to the Pop III star-formation rate density in the redshift range $7 < z < 9.5$.
We express the contribution of bright clumps associated with massive hosts ($M_\star > 10^9\,M_\odot$) to the Pop~III SFRD as :
\begin{equation}
 \rho_{\rm SFR,III}^{\rm bright,massive,UL}(z)=
 n_{\rm massive}(z)
 \frac{\mu_{\rm P}^{\rm UL}}{N_{\rm gal}}
 \langle \mathrm{SFR}_{\rm III}\rangle_{>L_{\rm lim}}
 \label{eq:bright_sfrd_count}
\end{equation}
where $\langle \mathrm{SFR}_{\rm III}\rangle_{>L_{\rm lim}}$ is the mean SFR per Pop~III clump above the \HeII luminosity survey limit, $N_{\rm gal}=7$, and $\mu_{\rm P}^{\rm UL}$ is the one-sided Poisson bound from Section~\ref{sec:popiii-density}.

In order to perform this calculation, we must adopt some assumptions. 
First, we have to assume a stellar mass function (SMF) at the redshift of our study ($n_{\rm massive}(z)$). We will use the same calculations made in Section~\ref{sec:popiii-density}, based on the recent studies by \citet{weibel24} and \citet{harvey25}.
In addition, we need a conversion between $L_{HeII\, 1640}$ and the SFR of the Pop III clump. Assuming an approximately constant SFR in the first $1$ Myr (our observability window), we can write : 
\begin{equation}
 L_{HeII\, 1640}=k_{1640}(\mathrm{IMF},t,Z,f_{\rm esc})\,
 \frac{\mathrm{SFR}_{\rm III}}{M_\odot\,\mathrm{yr}^{-1}}.
 \label{eq:heii_sfr}
\end{equation}

Using the representative Pop~III calibrations of \citet{schaerer03}, we consider three Salpeter-type IMFs with stellar mass ranges of $50$--$500\,M_\odot$, $1$--$500\,M_\odot$, and $1$--$100\,M_\odot$, corresponding to $k_{1640}=6.13\times10^{41}$, $9.57\times10^{40}$, and $1.76\times10^{40}\,\mathrm{erg\,s^{-1}}$, respectively, for a star-formation rate of $1\,M_\odot\,\mathrm{yr^{-1}}$. These calibrations also assume zero-metallicity stellar populations and zero escape fraction. 
These values should thus be adopted as specific cases, which might differ if we vary the IMF slopes or consider binary evolution, stellar mass loss, nebular transfer and escaping ionizing radiation. Applying Eq.~\ref{eq:heii_sfr} with our assumptions, we obtain an IMF-dependent SFR threshold of the survey ranging from $L_{\mathrm{HeII},\rm lim}/k_{1640}\simeq0.60\,M_\odot\,\mathrm{yr^{-1}}$ for the top-heavy IMF to $\simeq20\,M_\odot\,\mathrm{yr^{-1}}$ for a $1$-$100\,M_\odot$ IMF.

The mean SFR per clump can be written as the mean He~\textsc{ii} luminosity above the survey threshold, $\langle L_{HeII 1640}\rangle_{>L_{\rm lim}}$, divided by $k_{1640}$. Since the data do not measure a Pop~III luminosity function, we use as a first approximation the value obtained from the simulations in \citet{venditti24,venditti26}, namely $\langle L_{1640}\rangle_{>L_{\rm lim}} = 6 \times 10^{41}\,\mathrm{erg\,s^{-1}}$. Therefore, the mean Pop III SFR per clump above the \HeII luminosity limit for the top-heavy IMF ($50$-$500\,M_\odot$) becomes $\langle \mathrm{SFR}_{\rm III}\rangle_{>L_{\rm lim}}$ $=$ $\langle L_{1640}\rangle_{>L_{\rm lim}}/k_{1640}$ $\simeq 0.98\,M_\odot\,\mathrm{yr^{-1}}$.


Being inferred from the full seven-galaxy sample, $\langle N\rangle_{\rm env}^{\rm UL}=\mu_{\rm P}^{\rm UL}/N_{\rm gal}$ represents a sample-averaged upper limit on the mean number of bright Pop~III clumps per massive host. 
Using the SMF of \citet{harvey25} at $z \simeq8$, from Equation \ref{eq:bright_sfrd_count} we obtain a $1 \sigma$ upper limit on $\rho$ as : 
\begin{align}
 \rho_{\rm SFR,III}^{\rm bright,massive,UL}
 = 1.16 \times10^{-5}\,
 M_\odot\,\mathrm{yr^{-1}\,cMpc^{-3}}.
 \label{eq:sfrd_worked_example}
\end{align}
and a factor of $\sim3$ higher with the SMF of \citet{weibel24}. Figure~\ref{fig:popiii-sfrd} shows the resulting $1 \sigma$ limits for all three IMF choices. In Table \ref{tab:gehrels_limits} we also include the $2$ and $3 \sigma$ upper limits on $\rho_{\rm SFR,III}^{\rm bright,massive}$ for the two analysed SMFs. 

Our results cannot be compared directly to predictions for the total cosmic Pop~III SFRD, since they refer only to the Pop~III stars accessible with our survey, in particular to the subset of He\,\textsc{ii}-bright Pop~III clumps around massive hosts and accessible with the IFU, and depend explicitly on the adopted LF and IMF. Nevertheless, the comparison is informative, as shown in detail in Figure~\ref{fig:popiii-sfrd}. The representative $z\simeq8$ limits for the top-heavy IMF lie approximately $1$ order of magnitude below the total Pop~III SFRD predicted by \citet{venditti23}, but this does not imply any tension because that model includes the full cosmic Pop~III activity. 
Likewise, our constraints remain consistent with the Pop~III levels predicted by \citet{sarmento18} and \citet{jaacks19}. Compared with the Pop~II SFRD curve from \citet{venditti23}, our limits indicate that even the maximally allowed contribution from such bright Pop~III stellar pockets would represent only a minor fraction ($\sim 0.1 \%$) of the total cosmic star-formation budget at these redshifts. Finally, the large separation between the three IMF-dependent bands also highlights the important role of the assumed IMF, as different IMFs translate into markedly different SFRD limits.

\section{A Pop III clump candidate at $z\sim8$ from less restrictive selection criteria}
\label{sec:popiii_candidate}

\begin{figure}[t]
  \centering
  \includegraphics[width=\columnwidth,trim={0cm 0cm 0cm 0cm},clip]{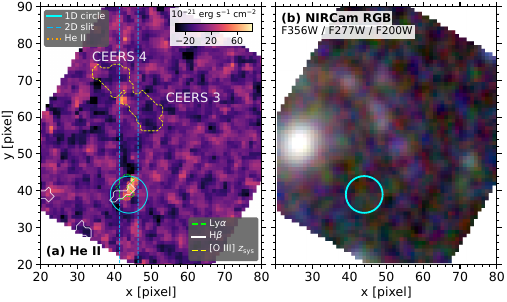}
  \caption{\textit{Left}: Spatial distribution of the Pop III clump candidate in the CEERS\,3+4 field. The \HeII $\lambda1640$ narrow-band map is shown with \HeII (orange), $\Lya$ (green), and \Hbeta (white) emission-line contours, highlighting their spatial association in the candidate clump. The cyan circle marks the aperture adopted for the 1D spectral extraction, while the cyan dashed lines delineate the synthetic pseudo-slit used to construct the 2D spectra. The red dashed contours represent the [O\,III] emission above $3\sigma$ at the systemic redshift of CEERS\,4, and are used to highlight the positions of the main galaxies CEERS\,3 and CEERS\,4 in the field of view. \textit{Right}: PSF-matched JWST/NIRCam RGB composite (F356W, F277W, F200W), covering the same sky region as the emission-line map. The NIRCam images, originally sampled at 0.03\arcsec\,pixel$^{-1}$, were reprojected onto the IFU spatial grid (0.05\arcsec\,pixel$^{-1}$) and astrometrically aligned with the IFU data. No imaging counterpart is detected at the position of the \HeII clump indicated by the cyan circle.}
\label{fig:heii_clump_map}
\end{figure}

\begin{figure*}[t]
  \includegraphics[page=1,width=\textwidth,trim={0cm 0cm 0.cm 0cm},clip]{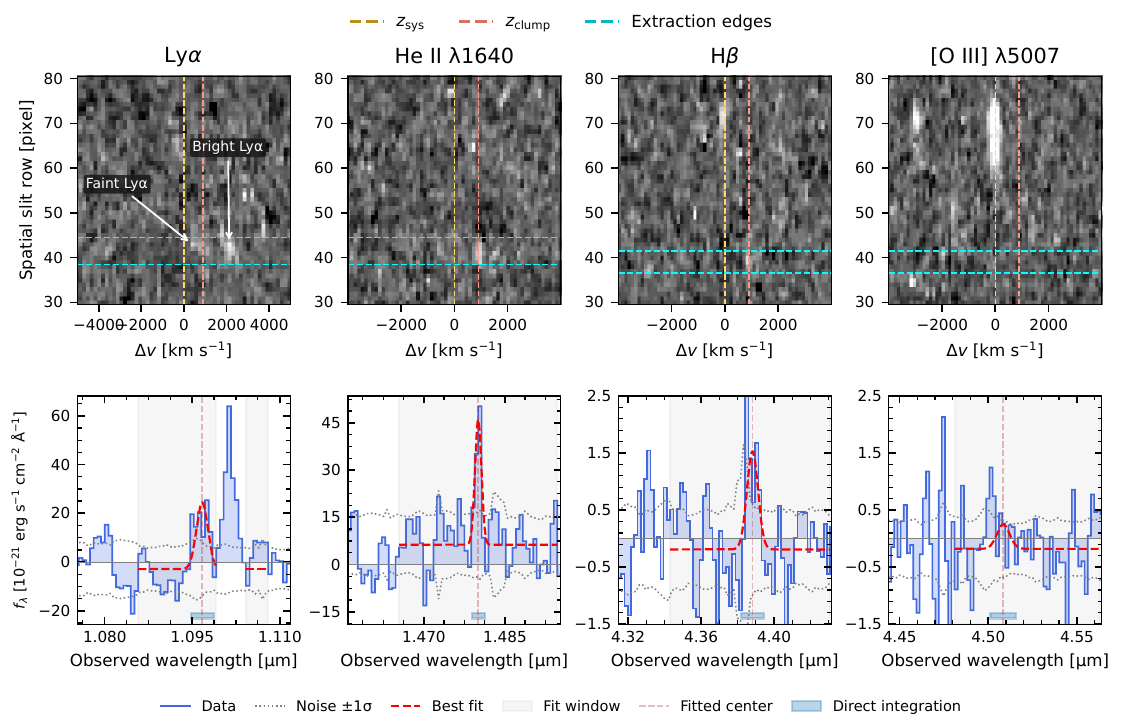}
  \caption{ Spectroscopic characterization of the Pop III clump candidate. The \textit{upper panels} show the pseudo-slit 2D spectra around $\Lya$, \HeII $\lambda1640$, \Hbeta, and [O\,III]$5007$, from left to right. In the 2D spectra, the cyan horizontal lines delimit the spatial extraction region, whereas the yellow and red vertical dashed lines indicate respectively the expected wavelengths at the systemic redshift of CEERS\,4 ($z_{\rm sys}$) and at the redshift inferred from \HeII ($z_{\rm clump}$). The rightmost and brightest Ly$\alpha$ clump is further redshifted by $+1200$ km/s compared to $z_{\rm clump}$. The \textit{bottom panels} present the corresponding aperture-extracted 1D spectra and emission-line fits. The 1D spectra are shown in blue, with the best-fitting Gaussian models overlaid as red dashed curves and the associated $1\sigma$ noise levels in grey. Shaded colored regions in the bottom represent $\pm 2 \sigma$ of the fitted lines and indicate the windows for direct integration of the line flux. In the Ly$\alpha$ spectrum, the fit isolates a tentative component close to the He\,II redshift, distinct from the more prominent redward feature. The \HeII and \Hbeta features are detected at approximately the same spatial and spectral position, where no significant [O\,III] emission is identified. }
  \label{fig:heii_clump_spectra}
\end{figure*}

The less restrictive clump-search configuration identifies $49$ distinct He\,II$\lambda1640$ clump candidates across the sample, compared with the smaller number obtained with our fiducial criteria. 
The most intriguing case is a \HeII clump detected around the interacting galaxy CEERS\,3+4 at $z\sim 8$ in the two narrow-band channels at $+750\,\mathrm{km\,s^{-1}}$ and $+1000\,\mathrm{km\,s^{-1}}$ from the systemic redshift ($7.99$) of the main galaxy. This clump appears spatially coincident with a faint H$\beta$, with a centroid separation below $0.2 \arcsec$, with no emission at the position expected for [O\,III] $\lambda5007$ (Fig.~\ref{fig:heii_clump_map}-\textit{left}). The combined \HeII+\Hbeta emitting clump is located in the southern part of the IFU field-of-view at a distance of $\sim 1.5 \arcsec$ ($\sim 7.4$ kpc) from CEERS 4. We find no interloper and no detectable counterpart to the \HeII+\Hbeta clump in the deep NIRCam imaging (\textit{right} panel of Fig.~\ref{fig:heii_clump_map}).
An additional emission component is detected around the expected wavelegth of Ly$\alpha$, but it has a more complex structure compared to the supposed \HeII.
In particular, the brightest component is located redward (at $+ 1200$ km/s) of the \HeII+\Hbeta clump, with contours that are slightly displaced, as shown in Fig.~\ref{fig:heii_clump_map}-\textit{left}. A fainter possible Ly$\alpha$ component lies at $<0.2 \arcsec$ from the \HeII clump centroid and closer to the \HeII redshift ($z_{Ly\alpha}=8.02412$, or $\Delta v\simeq+40\,\mathrm{km\,s^{-1}}$), but it has a too low S/N ($\simeq 2.5$) to claim a robust detection.
Even though this might appear as a compelling Pop III signature, the combination is less convincing under closer scrutiny, particularly once the empirical background statistics and the inferred physical properties of the clumps are analysed.

Regarding the background in the G140M grating, it yields on average $0.983$ positive clump detections per narrow-band map using our less restrictive detection criteria, as derived from the simulations described in Section \ref{app:background_statistics} in the Appendix. For the same sample size of $8$ galaxies and $13$ velocity channels explored, the number of detected \HeII clump candidates is comparable to the expected number of spurious detections. 
More decisively, the single coincident \HeII + \Hbeta detection is consistent with the number of spatially coincident spurious detections for two lines (one in G140M and one in G395M) expected from simulations ($3$-$6$ $\%$ using the less restrictive detection criteria, as shown in Table \ref{tab:mean_rate_coincidence_comparison}) 
for the entire sample at any velocity offset from the central galaxy (within $\pm 1500$ km/s) and any position within the IFU field-of-view \footnote{Repeating the simulations with detection thresholds set to the measured significances of the \HeII and \Hbeta emission for this candidate yields a spurious coincidence probability of $\sim 2\%$, which does not materially alter our interpretation.}.  
This analysis demonstrates that a double coincidence is an expected outcome of a sufficiently permissive search. 
In Table \ref{tab:mean_rate_coincidence_comparison} we also include the probability of a spurious triple detection, even though this does not apply to our bright Ly$\alpha$ clump because its offset of $\sim 1200$ km s$^{-1}$ from the main \HeII clump is much larger than the integration window of $500$ km s$^{-1}$ adopted in our simulations. 

Additionally, regarding the second, more physical argument, we derived the physical properties of the candidate from the supposed emission lines detected in the spectra. We examined the candidate using complementary extractions: a circular aperture centered on the \HeII emission peak and a five-pixel-wide pseudo-slit passing through the candidate and the brighter CEERS 4 galaxy, followed by a five-pixel spatial boxcar extraction. 
The circular region and pseudo-slit are indicated directly on the \HeII emission line map shown in Fig.~\ref{fig:heii_clump_map}. The extracted two- and one-dimensional spectra around the \HeII, $\Lya$, \Hbeta and \OIII lines are shown instead in Figure \ref{fig:heii_clump_spectra}. 
Aperture flux loss corrections have also been derived for each extraction method using point source injection experiments with 40 Monte Carlo realisations for each relevant line and grating. 
At the candidate position we measure aperture-corrected fluxes $F_{\mathrm{HeII}} = (7.2 \pm 1.2) \times \funit$ and $F_{\mathrm{H\beta}} = (2.9 \pm 0.8) \times \funit$, and with a $2 \sigma$ limit $F_{\mathrm{OIII} \lambda5007} < 1.7 \times \funit$. 
For both the bluer and redder grating, the candidate continuum remains undetected. We infer a \HeII luminosity of $L_{\mathrm{HeII} \lambda 1640} = (5.85 \pm 0.98) \times 10^{41}\,\mathrm{erg\,s^{-1}}$, which places the candidate within the bright He\,II regime produced by young Pop III clumps, and could be explained with a high Pop III star-formation efficiency ($0.3 < \eta < 0.5$, \Citealt{venditti26}). This value is a factor of $\sim7$ higher than the \HeII luminosity of Hebe and $\times 100$ higher than that estimated for AMORE6 \citep{curti26}, but lower than those of other \HeII bright Pop III candidates at $z=3$-$8$. 
The measured line fluxes imply a $F_{\mathrm{HeII} \lambda1640}$/$F_{\mathrm{H\beta}}$ ratio of $2.48\pm0.80$ and $F_{\mathrm{OIII} \lambda5007}$/$F_{\mathrm{H\beta}} <0.59$. 
While the lack of a significant metal line is compatible with very low metallicity, the \HeII/\Hbeta ratio is unusually high, well above the range of $0.4$-$1.5$ predicted by several Pop III models with different assumptions on mass loss rate, age, and IMF \citep{schaerer02,nakajima22,rusta26}. Additionally, the H$\beta$ line is broader than He\,II: the respective reported FWHMs of $570\pm40$ and $300\pm90\,\mathrm{km\,s^{-1}}$ imply a ratio of $1.90\pm0.59$. The H$\beta$ 2D morphology, dominated by a few bright pixels and an asymmetric low-level extension, cautions against assigning physical significance to this difference, especially since the He\,II fit is nearly unresolved. 
Regarding the Ly$\alpha$ line, the faint component at the same redshift of the \HeII candidate clump has a measured flux of $(4.2\pm1.5)\times\funit$ and FWHM $630\pm50\,\mathrm{km\,s^{-1}}$. This bright offset component has instead a flux of $(12\pm1.8)\times\funit$ and FWHM of $550\pm80\,\mathrm{km\,s^{-1}}$. Although neutral-gas resonant scattering and outflows can displace $\Lya$ peaks, offsets this large lie well beyond the $\sim100$-$500\,\mathrm{km\,s^{-1}}$ values reported for several $z>6$ emitters, even if broad wings can approach $1000\,\mathrm{km\,s^{-1}}$ \citep{saxena23,valentino22}. An offset of $1200$ km/s found for the brighter $\Lya$ peak is unlikely, suggesting a spurious nature of this feature. 
We therefore classify the CEERS\,3+4 clump as a possible but unlikely Pop III clump. 

The combination of a marginal and morphologically irregular \Hbeta feature, an extreme but uncertain line ratio, and the ambiguous $\Lya$ structure favours caution, despite the conspicuously bright \HeII luminosity. 
A genuine source with unusual excitation or radiative-transfer conditions remains possible. For example, a comparison to the three representative Pop III models of \citet{trussler23}, whose highest zero-age \HeII/\Hbeta ratio is $\simeq1.29$, indicates tension at only $\simeq1.5\sigma$. Therefore, the discrepancy is 
not a model-independent impossibility \citep{schaerer02,schaerer03}. Deeper IFU observations should revisit $\Lya$, \HeII $\lambda1640$ and $\lambda4686$ \AA, the Balmer lines, and the metal-line limits. 

The broader methodological lesson is equally important. In general, residual artefacts after pipeline outlier rejection cannot be exhaustively removed by either manual or automatic masking. Lowering the detection threshold can reveal real faint emission, but increases the incidence of isolated false positives and of chance associations, making empirical cube-background statistics and explicit two- and three-line coincidence tests indispensable to any credible search for faint Pop III clumps.

\section{Prospects for larger samples and deeper IFU observations}
\label{sec:prospects_for_larger_samples_and_deeper_ifu_observations}

Our non-detection, persisting even when adopting less restrictive detection criteria and probing fainter \HeII $\lambda1640$ emission down to $L_{\rm HeII}\simeq3.8\times10^{41}\,\mathrm{erg\,s^{-1}}$, is consistent with the narrow interval over which young Pop~III populations are expected to remain sufficiently luminous in \HeII to be detectable (Section~\ref{sec:fraction-massive-galaxies-hosting-popIII}). Indeed, both detection criteria probe a similarly narrow range of stellar ages ($\lesssim1$ Myr), suggesting that the slightly higher sensitivity of the less restrictive configuration does not substantially alter the observable lifetime of Pop~III clumps and the resulting constraints derived in the previous sections. This raises the question of whether future IFU surveys would benefit more from targeting a larger sample of massive galaxies or from reaching considerably fainter \HeII luminosities. 

In order to forecast the required survey size, accounting for the assumed luminosity and spatial selection, we consider the predicted fraction of massive galaxies ($M_\star>10^9\,M_\odot$) hosting observable Pop III clumps at $z \simeq 8$, which we have estimated from \texttt{dustygadget} simulations as $n_{\rm host} \simeq4.8\%$. If the targets are independent and representative, the probability of detecting at least one such system is $P(\geq1)=1-(1-f_{\rm host,sim})^{N_{\rm IFU}}$. This implies approximately $14$ and $47$ independent pointings for detection probabilities of $50\%$ and $90\%$, respectively, at the assumed completeness and sensitivity.  Therefore, a survey several times larger than the present one would be needed to secure a high probability of detecting at least one of these young, He\,\textsc{ii}-bright Pop III systems.

Deeper NIRSpec/IFU spectroscopy may instead provide access to fainter, potentially older Pop~III systems. Reducing the He\,\textsc{ii} $\lambda1640$ luminosity threshold from $3.8\times10^{41}$ to $10^{41}\,\mathrm{erg\,s^{-1}}$, which is the limit above which Pop III stars cannot be confused with Pop II stars \citep{venditti26}, would require approximately $14$ times longer integrations under background-limited conditions at fixed redshift and instrumental setup (i.e., $\sim 35$ hours at $z \sim 7$ in G140M). As an optimistic limiting case, we consider all eight surviving Pop~III clumps in the simulations within $7.5$ physical kpc of massive galaxies. Adopting the ratio of these eight clumps to the 62 massive galaxies as an effective detection incidence, $f_{\rm III,sim}^{\rm deep}=8/62\simeq12.9\%$ per pointing, approximately $6$ and $17$ independent IFU pointings would yield a $50\%$ and $90\%$ probability, respectively, of at least one detection, provided that all eight clumps are observable at the greater depth. In all cases, such efforts would require a large investment from the community, for example through a Multi cycle Treasury Program. 

These estimates illustrate the substantial gains potentially afforded by improved spectroscopic depth, even though they are necessarily approximate. The first reason is that the three-dimensional separation cut used in the simulations does not exactly reproduce the projected spatial selection of the IFU field of view. Secondly, the extent to which older populations would become detectable through \HeII emission remains strongly dependent on the model assumptions, such as the IMF, Pop III formation efficiency, and initial mass cloud.
Moreover, another caveat that we should consider if we will be able to probe the broader and older population of Pop III stars is that fainter \HeII emission may have non-Pop-III origins, including AGN, and would require additional diagnostic lines or constraints to establish its nature. Therefore, disentangling Pop III stars from other hard source contaminants will remain difficult. 

The difficulty of securing an unambiguous Pop~III detection with JWST, even with substantially deeper integrations, also motivates the use of alternative observational approaches or complementary facilities allowing multiplexity. 
One possible approach is to perform MSA observations with a slit-stepping approach, thereby covering larger portions of the sky with the MSA sensitivity, even though this approach has been tested in a limited number of programs (e.g., in GO 2123, \citealt{stanghellini26}). 
Looking ahead, ELT/HARMONI, an IFU spectrograph covering the wavelength range $0.75$-$2.45 \mu m$ at medium resolution (R$\simeq3000$-$7000$) may enable efficient spatially resolved searches for \HeII clumps in favorable redshift windows where the He\,\textsc{ii} line is not strongly affected by atmospheric absorption \citep{grisdale21,neichel26}. A source with the updated He\,\textsc{ii} luminosity of Hebe, $L_{\rm HeII}\sim8\times10^{40}\,\mathrm{erg\,s^{-1}}$ \citep{maiolino26}, would have a line flux of $F_{\rm HeII}\simeq1.0\times10^{-19}\,\mathrm{erg\,s^{-1}\,cm^{-2}}$ if placed at $z\simeq8$, comparable to the flux scale explored in earlier HARMONI simulations \citep{grisdale21}. A similar clump could be detected at $5 \sigma$ with $\sim50$ hours of integration in the most sensitive configuration. In the recent design, the widest IFU configuration provides a field of view of $\simeq5.1\arcsec\times3.8\arcsec$ with $25\,$mas spaxels, covering roughly twice the sky area of the NIRSpec IFU \citep{neichel26}. This could improve searches around individual massive galaxies and, for compact groups, encompass more than one galaxy in a single pointing. 
Overall, ELT/HARMONI could improve the observational efficiency in \HeII searches at high redshift, even though robust identification will continue to benefit from JWST access to rest-frame optical diagnostic lines. 

Future searches could also benefit from revisiting the target selection strategy as new theoretical predictions emerge regarding the conditions conducive to Pop III star formation. Our current survey was motivated by a specific set of theoretical predictions \citep{venditti23,venditti24}, whose implications for the optimal selection of Pop III-hosting environments may warrant further investigation. Even if the formation of Pop III clumps is triggered or facilitated by galaxy mergers, as discussed above, the short-lived nature of the bright \HeII phase makes their detection particularly challenging, given the substantially longer timescales over which interacting galaxies retain disturbed morphologies or multiple components \citep{lotz11,snyder17,conselice22}, even at the EoR (see also \citealt{calabro26} for an observational discussion). Consequently, the evolutionary stages probed by our observations may not necessarily coincide with the brief episodes of Pop III star formation, which may have already occurred or may still lie ahead.
A potentially more effective strategy would therefore be to prioritize galaxies undergoing intense episodes of star formation, under the hypothesis that a burst in the central galaxy may mark a particularly favorable phase of the interaction, characterized by enhanced gas accretion and/or strong gravitational perturbations. It is intriguing in this respect that the Pop III candidate identified in this work lies in the outskirts of CEERS~3+4, a galaxy pair currently undergoing a vigorous starburst. Similarly, Hebe is found in the vicinity of GN-z11, an actively star-forming galaxy whose reconstructed star formation history suggests a peak in SFR approximately $10$-$20$ Myr prior to the observed epoch \citep{tacchella23}. Although purely suggestive at present, these findings provide further motivation to explore whether the recent star formation history of massive galaxies can serve as an additional selection criterion in future searches for Pop III star formation.

\section{Uncertainties from binary evolution and Pop III star-formation in dense environments}
\label{sec:popiii_binary_uncertainties}

The theoretical predictions adopted in this work are subject to several uncertainties that may significantly affect the predicted \HeII luminosities and the abundance of observable Pop~III clumps.
First, some uncertainties arise from environmental processes that are not explicitly incorporated into our statistical comparison. In particular, galaxy interactions and mergers may redistribute chemically pristine gas or trigger localized episodes of primordial star formation, potentially enhancing the incidence of Pop III clumps in the environment of interacting massive galaxies \citep{magnus23}. Since several of our targets exhibit morphological evidence of mergers or interactions, they do not necessarily follow the predictions for an unbiased massive-galaxy population. They might have more frequent and more powerful Pop III formation episodes, although the magnitude of such environmental effects remain uncertain.

Moreover, our stellar-evolution and nebular-emission prescriptions do not self-consistently account for interacting binaries or their evolutionary products. Numerical simulations suggest that the fragmentation of primordial gas clouds can lead to the formation of gravitationally bound multiple Pop III systems \citep[e.g.,][]{chon24}, while observational evidence suggests that stellar multiplicity remains remarkably high even at low metallicity. In particular, \citet{sana25} find that at least $\sim70\%$ of O-type stars in the Small Magellanic Cloud ($Z\sim0.2\,Z_\odot$) belong to close binary systems, with a comparable fraction expected to undergo binary interactions during their lifetimes. Although extrapolating these findings to zero metallicity remains speculative, they raise the possibility that most, or even nearly all, massive Pop~III stars within our adopted IMF range ($50$-$500\,M_\odot$) could form in multiple systems. This highlights the need for a more detailed investigation of binary evolution in primordial stellar populations, which has remained largely unexplored so far. Among the few studies addressing this question, \citet{tsai23} modelled the evolution of interacting Pop~III binaries, finding that mass transfer and the resulting rejuvenation of companion stars can prolong their main-sequence lifetimes and enhance their integrated UV photon production. However, while the total yields of H-ionizing and Lyman-Werner photons can increase by up to $\sim46\%$ and $\sim89\%$, respectively, the enhancement in He$^+$-ionizing photons remains limited to $2\%$. Although these models do not produce an emergent spectrum and do not predict the nebular \HeII luminosities, they suggest that a longer-lived ionizing contribution from Pop III binaries could potentially increase the fraction of Pop~III clumps observable above our \HeII detection threshold. Whether this effect can significantly prolong the phase of strong \HeII $\lambda1640$ emission, however, remains uncertain and requires dedicated population-synthesis and nebular-emission modelling \citep[see also][]{lecroq25}.

One possible binary product is an envelope-stripped star, whose hydrogen-rich envelope has been removed by a companion, exposing a hot, helium-rich interior. Such stars can sustain hard ionizing emission for tens of Myr in the relatively metal-rich populations considered by \citet{gotberg19}. Their contribution to He$^+$ ionization, however, becomes negligible in the lowest-metallicity models ($Z=0.0002$; their Fig.~A.4), because weak winds leave enough surface hydrogen to soften the emergent spectrum. These calculations do not reach $Z=0$ or include the most massive Wolf-Rayet-like stripped stars, while the wind strengths themselves remain uncertain \citep{gotberg23}. Stripped stars therefore seem less promising as major \HeII sources at very low metallicity under current assumptions, although their possible contribution in pristine populations remains poorly explored.

Another uncertainty is the stellar mass formed in an individual primordial burst. The radiation-hydrodynamical simulations in \citet{jeong26} produce intense Pop~III episodes approaching a total Pop III stellar mass of $10^6\,M_\odot$ at zero metallicity, with rapid self-enrichment limiting continued pristine star formation. At fixed IMF and nebular conditions, the \HeII luminosity scales approximately linearly with the stellar mass \citep{venditti24}. Increasing the mass of a Pop~III clump from $6\times10^5\,M_\odot$ to $10^6\,M_\odot$ would therefore enhance its luminosity by a factor of $\sim1.7$, making it more readily detectable.
A more top-heavy IMF could further enhance the initial \HeII luminosity, although the shorter lifetimes of the most massive stars may also lead to a more rapid decline in the ionizing emission. Consistent with this expectation, \citet{katz23} find that \HeII luminosities typically decrease by nearly two orders of magnitude within $\sim5$ Myr for their adopted top-heavy IMF, and their emission declines much more rapidly compared to less top-heavy stellar populations.
As an additional possibility, chemically homogeneous evolution (CHE), potentially driven by rapid stellar rotation, could substantially enhance the production of He$^+$-ionizing photons of Pop III stars, and hence the \HeII luminosity at fixed stellar mass \citep{sibony22,liu25}. However, the fraction of Pop~III stars undergoing CHE, as well as its quantitative impact on the strength and duration of nebular \HeII emission, remains poorly constrained.

Future models combining stellar population synthesis, binary evolution, and nebular emission will provide more accurate predictions of the evolution of $L_{1640}(t)$, the observability timescale, and the resulting abundance of detectable Pop~III clumps. Importantly, our non-detections and observational limits provide valuable empirical constraints against which these more sophisticated models can be tested.

\section{Summary and conclusions}
\label{sec:summary-and-conclusions}

Recent discoveries of promising Pop III candidates with exceptionally bright \HeII$\lambda1640$ emission ($L_{\rm HeII}\sim10^{42}$ erg s$^{-1}$; \citealt{maiolino24,wang24,mondal25,roberts26}) raise the possibility that similarly luminous, short-lived Pop III bursts remain undetected at the epoch of reionization, partly owing to the limited spatial coverage of conventional NIRSpec/MSA spectroscopy. Cosmological simulations further suggest that the halos of massive galaxies provide particularly favourable environments for primordial star formation \citep{venditti23,visbal26}. 

Motivated by these observational and theoretical considerations, we designed a dedicated JWST/NIRSpec IFU survey (GO 7014) to systematically search for such luminous Pop III clumps in and around massive galaxies ($M_\star \gtrsim 10^9\,M_\odot$) at reionization ($7<z<9.5$).
Our survey reaches a representative \HeII luminosity limit of  $3.8\times10^{41}$ erg s$^{-1}$, below that of most bright Pop III  candidates reported so far. The NIRSpec IFU enables us to probe  projected distances of up to $\sim7.5$ kpc from the host galaxies,  encompassing $\sim70$-$80\%$ of the predicted spatial distribution  of Pop III clumps around massive galaxies \citep{venditti23}.  Most of our targets also exhibit signatures of interactions or  mergers, which may further favour late Pop III star formation \citep{magnus23}.

In this work, we have presented the full observational strategy, data reduction, and analysis methodology of the survey. Using medium-resolution NIRSpec IFU spectroscopy with the G140M/F100LP and G395M/F290LP grating-filters, covering the rest-frame UV and optical, we systematically searched for \HeII$\lambda1640$ emission spatially coincident with Balmer lines. 
Extensive simulations were performed to characterize the background noise, assess the reliability of candidate detections, and quantify the probability of spurious line associations, ensuring a robust and homogeneous identification of potential Pop III clumps across the survey.

The main results of our investigation can be summarized as follows:

\begin{itemize}

\item Across the eight observed galaxy environments, we find no robust Pop~III clump with \HeII $\lambda1640$ emission and spatially coincident Balmer-line emission at a consistent velocity offset from the systemic redshift of the central galaxy. Considering our \HeII luminosity sensitivity reaching $L_{\rm HeII}\simeq3.8\times10^{41}\,\mathrm{erg\,s^{-1}}$, estimated from simulations, we find no Pop III systems resembling the \HeII-bright, Pop~III candidates recently found at $z=3$-$8$ \citep[e.g.,][]{wang24,mondal25,roberts26}.

\item We derive a $1\sigma$ upper limit of $23\%$ on the fraction of massive galaxies hosting \HeII-bright Pop~III clumps, corresponding to a number-density upper limit of $1.2\times10^{-5}\,\mathrm{cMpc}^{-3}$ at $z\simeq8$, using the stellar-mass function of \citet{harvey25}. 
Our observational constraints are consistent with theoretical expectations from \texttt{dustygadget} simulations \citep{dicesare23,venditti24,venditti26}, which predict lower fractions and lower number densities of observable Pop III clumps under the assumptions of an instantaneous Pop III burst with an IMF ranging $50$-$500$ M$_\odot$, zero metallicity (pristine case), and a total clump stellar mass of $\sim6 \times 10^5$ M$_\odot$ (corresponding to an efficiency of star-formation of $30\%$). These low predicted values are primarily due to the rapid fading of the \HeII line during the average lifetime of these stars ($\sim 3$ Myr), thus to the short observability window at our sensitivity ($\lesssim1$ Myr). 

\item Based on the incidence of young Pop~III clumps in massive host galaxies in the \texttt{dustgadget} simulations ($3/62\simeq4.8\%$), we estimate that $\sim 47$ IFU pointings would be required to achieve a $90\%$ probability of at least one detection at our current sensitivity. Alternatively, substantially deeper observations, reaching \HeII luminosities of $\sim10^{41}\,\mathrm{erg\,s^{-1}}$, could potentially reveal a larger fraction of alive Pop~III stars. In an optimistic scenario where such IFU observations could probe the broader population of Pop~III clumps with a stellar age $\lesssim 3$ Myr, the effective detection incidence could increase to $8/62\simeq12.9\%$, reducing the required sample to $\sim 17$ pointings for the same level of probability and with an exposure time of $\sim 35$ hours at $z \sim 7$ in G140M. Although these estimates depend on the assumed model, they suggest that both deeper spectroscopy and larger samples of massive galaxies offer promising avenues for detecting late Pop~III star formation. In addition, future Pop III searches may benefit from exploring alternative target selection strategies, such as preferentially targeting galaxies undergoing intense starbursts.

\item Finally, adopting less restrictive detection criteria, we identify a Pop III candidate in the field of the galaxy pair CEERS 3+4, with spatially coincident \HeII and \Hbeta emission, a possible double-component $\Lya$ profile, and no detectable \OIII$5007$ counterpart. We currently favour a spurious association, given the extreme \HeII/\Hbeta ratio ($\simeq 2.5$) and the large \Lya velocity offset ($\sim1200\,\mathrm{km\,s^{-1}}$). The occurrence of a single such association in our survey is also consistent with the chance-coincidence statistics inferred from our simulations. We emphasize the importance of a rigorous empirical characterization of the background, detection completeness, and spurious coincidence probabilities, tailored to the adopted reduction and detection procedures, for establishing credible Pop III candidates in future surveys.

\end{itemize}

Overall, our results highlight the challenges and future prospects of identifying pristine Pop~III stellar populations through their \HeII $\lambda1640$ emission. Expanding the number of galaxies targeted by deep IFU spectroscopy, while probing a broader range of galactic environments, will be crucial to determining whether late Pop~III star formation is more widespread than suggested by the short-lived phase of strong \HeII emission. Furthermore, our observational limits provide valuable empirical constraints for future Pop~III models incorporating interacting binaries, stripped stars, and more sophisticated stellar chemical compositions. 

\begin{acknowledgements}
The research activities described in this paper were carried out with contribution of the Next Generation EU funds within the National Recovery and Resilience Plan (PNRR), Mission 4 – Education and Research, Component 2 – From Research to Business (M4C2), Investment Line 3.1 – Strengthening and creation of Research Infrastructures, Project IR0000034–“STILES – Strengthening the Italian Leadership in ELT and SKA”. MC acknowledges support from the INAF GO Grant 2024 ”Revealing the nature of bright galaxies at cosmic dawn with deep JWST spectroscopy”. AC acknowledges support from the INAF GO Grant 2026 “Investigating the assembly of massive galaxies and Population III star formation at the epoch of reionization”. RV was supported by the NOMIS-Fellowship Program. GV acknowledges financial support from the Italian National Institute for Astrophysics (INAF) under the IAF - Astrophysics Fellowships in Italy grant CUP C59J21034720001 - ``AD MAJORA'' and from European Union's HE ERC Starting Grant No. 101040227 - WINGS.
\end{acknowledgements}

{}

\clearpage

\appendix

\section{General properties of the observed sample}\label{app:properties-observed-sample}


\begin{table}[t]
\centering
\footnotesize
\renewcommand{\arraystretch}{1.15}
\setlength{\tabcolsep}{2.5pt}
\resizebox{\columnwidth}{!}{%
\begin{tabular}{@{}l c c c c c c@{}}
\toprule
Galaxy & RA & DEC & $z_{\rm spec}$ 
& $M_{1500}$ 
& $\log_{10} M_\ast$ 
& $\log_{10} \mathrm{SFR}$ \\
& deg & deg & & mag 
& $M_\odot$ & $M_\odot$/yr \\
\midrule

\multicolumn{7}{@{}l}{\textbf{Pointing 1} -- merger} \\
Gz9p3 & 3.617197 & -30.425532 & 9.3127
& $-21.62^{+0.06}_{-0.06}$
& $9.45 \pm 0.19$
& $1.50 \pm 0.25$ \\

\midrule
\multicolumn{7}{@{}l}{\textbf{Pointing 2} -- merger} \\
YD1 & 3.603832 & -30.381892 & 7.8778
& $-18.72^{+0.08}_{-0.07}$
& $9.09 \pm 0.21$
& $1.06 \pm 0.28$ \\
YD4 & 3.603884 & -30.382261 & 7.8742
& $-20.42^{+0.06}_{-0.05}$
& $9.63 \pm 0.19$
& $1.67 \pm 0.26$ \\
YD7E & 3.603393 & -30.382242 & 7.8721
& $-19.44^{+0.06}_{-0.05}$
& $8.94 \pm 0.16$
& $0.92 \pm 0.21$ \\
YD7W & 3.603287 & -30.382241 & 7.8721
& $-18.34^{+0.06}_{-0.05}$
& $8.57 \pm 0.18$
& $0.56 \pm 0.23$ \\
ZD1 & 3.603588 & -30.382424 & 7.88
& $-17.89^{+0.09}_{-0.09}$
& $8.15 \pm 0.20$
& $0.02 \pm 0.25$ \\
s1 & 3.603660 & -30.381919 & 7.8732
& $-17.31^{+0.14}_{-0.13}$
& $7.86 \pm 0.27$
& $-0.19 \pm 0.34$ \\

\midrule
\multicolumn{7}{@{}l}{\textbf{Pointing 3} -- merger} \\
ZD3 & 3.606462 & -30.380975 & 7.8808
& $-19.32^{+0.06}_{-0.05}$
& $8.38 \pm 0.19$
& $0.39 \pm 0.24$ \\
ZD6 & 3.606567 & -30.380902 & 7.8797
& $-19.23^{+0.06}_{-0.05}$
& $8.89 \pm 0.18$
& $0.89 \pm 0.23$ \\
ZD12E & 3.606953 & -30.380807 & 7.8782
& $-18.85^{+0.06}_{-0.05}$
& $8.14 \pm 0.23$
& $0.12 \pm 0.28$ \\
ZD12W & 3.607005 & -30.380698 & 7.8759
& $-18.98^{+0.06}_{-0.05}$
& $8.37 \pm 0.18$
& $0.29 \pm 0.22$ \\

\midrule
\multicolumn{7}{@{}l}{\textbf{Pointing 4} -- merger} \\
CEERS 3 & 215.005179 & 52.996575 & 8.005
& $-19.82^{+0.24}_{-0.19}$
& $9.47 \pm 0.23$
& $1.48 \pm 0.31$ \\
CEERS 4 & 215.005379 & 52.996701 & 7.995
& $-18.55^{+0.38}_{-0.28}$
& $9.57 \pm 0.26$
& $1.56 \pm 0.33$ \\

\midrule
\multicolumn{7}{@{}l}{\textbf{Pointing 5} -- isolated} \\
CEERS 20 & 214.830682 & 52.887771 & 7.764
& $-18.83^{+0.36}_{-0.37}$
& $9.80 \pm 0.29$
& $1.67 \pm 0.41$ \\

\midrule
\multicolumn{7}{@{}l}{\textbf{Pointing 6} -- isolated} \\
CEERS 749 & 215.002837 & 53.007588 & 7.090
& $-18.42^{+0.17}_{-0.14}$
& $9.01 \pm 0.28$
& $0.75 \pm 0.32$ \\

\midrule
\multicolumn{7}{@{}l}{\textbf{Pointing 7} -- merger} \\
CEERS 829N & 214.861590 & 52.876160 & 7.17
& $-19.17^{+0.07}_{-0.07}$
& $7.87 \pm 0.24$
& $-0.12 \pm 0.30$ \\
CEERS 829S & 214.861576 & 52.876033 & 7.17
& $-18.49^{+0.10}_{-0.09}$
& $7.96 \pm 0.25$
& $-0.11 \pm 0.26$ \\

\midrule
\multicolumn{7}{@{}l}{\textbf{Pointing 8} -- merger} \\
CEERS 1019 & 215.035390 & 52.890669 & 8.679
& $-22.21^{+0.06}_{-0.05}$
& $9.77 \pm 0.22$
& $1.70 \pm 0.26$ \\

\bottomrule
\end{tabular}%
}
\caption{Observations and galaxy properties, grouped by pointing (observation ID). For each pointing, the interaction class of the galaxies in the IFU is specified. Galaxy rows list the sky coordinates (RA and DEC), spectroscopic redshift, rest-frame UV absolute magnitude at 1500\,\AA\ ($M_{1500}$), stellar mass ($M_\ast$), and star-formation rate (SFR) averaged over the last 100\,Myr. Asymmetric uncertainties on $M_{1500}$ are reported as superscripts and subscripts. Stellar masses and SFRs are expressed as $\log_{10}(M_\ast/M_\odot)$ and $\log_{10}[\mathrm{SFR}/(M_\odot\,\mathrm{yr}^{-1})]$, respectively. Stellar masses, SFRs, and UV absolute magnitudes of all galaxy components in pointings 1, 2, and 3 are corrected for gravitational lensing magnification, adopting $\mu=1.66$ for Gz9p3, $\mu\simeq2.0$ for the galaxies in pointing 2, and $\mu\simeq1.95$ for those in pointing 3, based on the Abell~2744 lensing model of \citet{bergamini23}. For Gz9p3, useful references are \citet{boyett24,ikeda26}. The interacting system in pointing 2 has been studied by \citet{morishita23,hashimoto23,carniani20,venturi24}. The interacting system in pointing 3 has been discussed in \citet{morishita23,morishita25a}. Finally, the galaxy CEERS 1019 in pointing 8 is also studied by \citet{larson23,tang23,whitler26,zamora26}.}
\label{tab:table1_sfr}
\end{table}

In this section we briefly introduce the galaxies targeted by the GO 7014 JWST program, describing their peculiar features and summarizing the properties found by previous observations. The galaxies targeted by the GO 7014 JWST program span a broad range of UV luminosities, star-formation rates, morphologies, and environments. 

\paragraph{\textbf{Gz9p3.}}
Gz9p3 is a rare and exceptionally UV-bright interacting galaxy confirmed at $z_{\rm spec}=9.313$ by \citet{castellano23} and \citet{boyett24}, with $M_{\rm UV}\simeq-21.7$ and an estimated stellar mass of $2.5 \times 10^9\,M_\odot$ \citep{boyett24}. Its NIRCam morphology reveals multiple clumpy structures and a prominent extended component, consistent with an ongoing interaction or merger. Recent high-resolution (R$\sim 2700$) NIRSpec/IFU observations identify two main regions, referred to as the `core'' and `tail'', with markedly different gas densities, metallicities, and specific star-formation rates \citep{ikeda26}. They also detect a broad emission component of the [O\,{\sc iii}]$\lambda5007$ line across most of the system, which they interpret as an ionized gas outflow.  

\paragraph{\textbf{The $z\simeq7.88$ protocluster}}
Two of our GLASS pointings target massive galaxy groups embedded in the protocluster A2744-z7p9OD at $z\simeq7.88$ \citep{morishita23}, one of the highest-redshift spectroscopically confirmed protoclusters currently known. 
\citet{morishita23} identified seven galaxies within a projected radius of $\sim 60$ kpc, with an overdensity exceeding $20$ times that expected for a random field and a total halo mass of at least $\sim4\times10^{11}\,M_\odot$. Subsequent observations have revealed an even richer and more complex structure. In the central region, \citet{hashimoto23} detected four [O\,{\sc iii}]-emitting galaxies within only $\sim3''\times3''$ (corresponding to approximately $11\times11$ physical kpc), namely YD1, YD4, YD7, and ZD1, which are targeted by our second pointing. Their morphology and relative positions indicate a multiple-merger configuration. According to cosmological simulations, these galaxies may merge within a few to several tens of Myr into a galaxy with a stellar mass of order $6\times10^9\,M_\odot$ \citep{hashimoto23}. 
In addition, \citet{morishita25a} identified [O\,{\sc iii}] emission from the massive galaxies ZD3, ZD6, and the newly confirmed member ZD12, together with several compact [O\,{\sc iii}]-emitting regions and UV-bright clumps, which are all covered by the third pointing of our NIRSpec-IFU program. They also find large spatial variations in gas-phase metallicity between individual regions in this system, suggesting rapid and spatially inhomogeneous chemical enrichment driven by intense star formation and merger activity \citep{morishita25a}. We retain the original source nomenclature adopted in the studies introducing these systems in order to facilitate comparison with the existing literature.

\paragraph{\textbf{CEERS~3 and CEERS~4.}}
CEERS~3 and CEERS~4 are likely members of the same interacting system, separated by only $\sim3$ kpc in projection and by approximately $300$ km s$^{-1}$ in velocity space. The two components have similar stellar masses and SFRs of $\sim 3 \times 10^9$ M$_\odot$ and $\sim 30$ M$_\odot$/yr, respectively.

\paragraph{\textbf{CEERS~20 and CEERS~749.}}
CEERS~20 and CEERS~749 appear isolated in the NIRCam images, and have stellar masses of approximately $3.6\times10^9\,M_\odot$ and $2.3\times10^9\,M_\odot$, respectively. Both systems show several clumpy structures within the $\sim3''\times3''$ field of view, possibly tracing recent star-forming complexes or lower-mass neighbouring galaxies. 

\paragraph{\textbf{CEERS~829.}}
CEERS~829 presents an intriguing disturbed morphology. The new IFU observations show that this galaxy has a companion (ID 69805 in the Astrodeep catalog by \citealt{merlin24}) at the same redshift $z_{\rm spec} = 7.17$ of CEERS~829, located in the northern part and separated by $0.5 \arcsec$ (Fig. \ref{fig:cutouts}). 

\paragraph{\textbf{CEERS~1019.}}
CEERS~1019 (also known as EGSY8p7) is a massive galaxy at $z\simeq8.68$ whose nature has been the subject of extensive debate. Early NIRSpec observations reported a tentative broad H$\beta$ component, which was interpreted as possible evidence for an AGN and an accreting supermassive black hole \citep{larson23}. However, deeper spatially resolved NIRSpec/IFU observations have substantially revised this interpretation. \citet{zamora26} detect both H$\beta$ and [O\,{\sc iii}] broad emission components with FWHM $\sim650$ km s$^{-1}$ extending over $\sim 1$ kpc, which they interpret as originating from a powerful gas outflow sustained by stellar feedback rather than from an AGN. The same scenario is suggested by the comparison with photoionization and radiative-shock models \citep{zamora26}. CEERS~1019 is also a known Ly$\alpha$ emitter \citep{tang23} and is surrounded by a candidate galaxy overdensity, with a galaxy number density approximately four times higher than the field average \citep{whitler26}.

In Table \ref{tab:table1_sfr}, we summarize the morphological class of each target, and include the main references for previous investigations. We also specify the names of each individual component or galaxy observed within the same IFU field-of-view (see also Figure \ref{fig:cutouts}).
For each of these components, we have derived the spectroscopic redshfit (also included in the table), by fitting the main optical rest-frame lines available from our data or from complementary observations. 

Each of these components is associated with multi-band HST and JWST photometry from the ASTRODEEP-JWST photometric catalog \citep{merlin24}, with broad-band coverage extending from the HST/ACS F435W to the JWST/NIRCam F444W filter, corresponding to an observed wavelength range of approximately $0.43$-$4.44$ $\mu$m. We derived stellar masses and star formation rates (SFRs) from this photometry through spectral energy distribution (SED) fitting with CIGALE \citep{boquien19}, following the same procedure adopted in C24 for the parent sample in the CEERS and GLASS fields.
In brief, the SEDs were fitted at fixed $z_{\rm spec}$ using the stellar population synthesis models of \citet{bruzual03}, adopting a Chabrier initial mass function \citep{chabrier03}. The fitting was performed using the available NIRCam broad-band photometry (covering approximately $0.5$-$8\,\mu$m) from \citet{finkelstein23} for the CEERS field and \citet{paris23} for the GLASS field. The star-formation histories (SFHs) were parametrized as a delayed-$\tau$ model describing the main secular component, with the addition of a recent exponentially declining burst with an age between $5$ and $50$ Myr. Nebular emission was included in the SED models, assuming a gas-phase metallicity equal to the stellar metallicity ($Z_{\rm gas}=Z_\ast$, spanning $0.0004$-$0.02$), and an ionization parameter in the range $-3<\log U<-2$. Dust attenuation was modelled using a Milky Way extinction curve \citep{cardelli89}, with E(B-V)$_{\rm stellar}$ ranging from $0$ to $3$. The same SED-fitting procedure was used to derive the rest-frame UV absolute magnitude at $1500$~\AA\, $M_{\rm UV}$, for the galaxies in the sample. For more details on the SED-fitting procedure, we refer to C24.
In Table \ref{tab:table1_sfr} we include both the results on M$_\star$ and the SFR (averaged over the last $100$ Myr) for the observed targets.

\section{Background Statistics and emission line clumps detection}


In this Section we quantify the non-Gaussian background in the observed spectral cubes. We then explore the purity and completeness of different detection algorithms by injecting and recovering artificial clumps in the observed cubes. We better describe the default detection method adopted throughout the paper and a less restrictive prescription that is used for deeper searches. 
In the last subsection, we assess the global probability of chance spatial coincidences of two or three spurious detections.

\subsection{Empirical background statistics}\label{app:background_statistics}

\begin{figure*}[t]
\centering\includegraphics[width=0.485\textwidth]{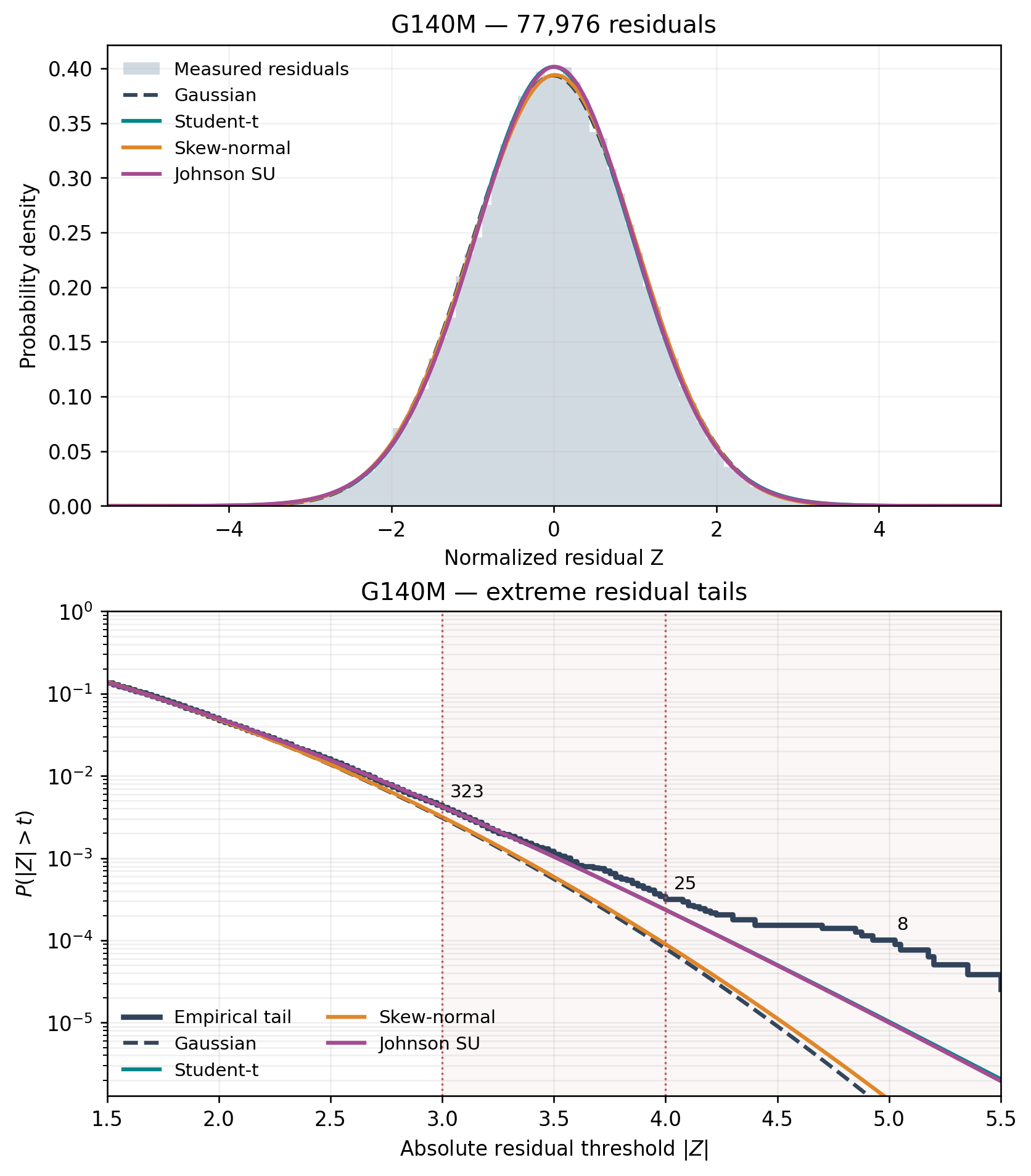}\hfill\includegraphics[width=0.485\textwidth]{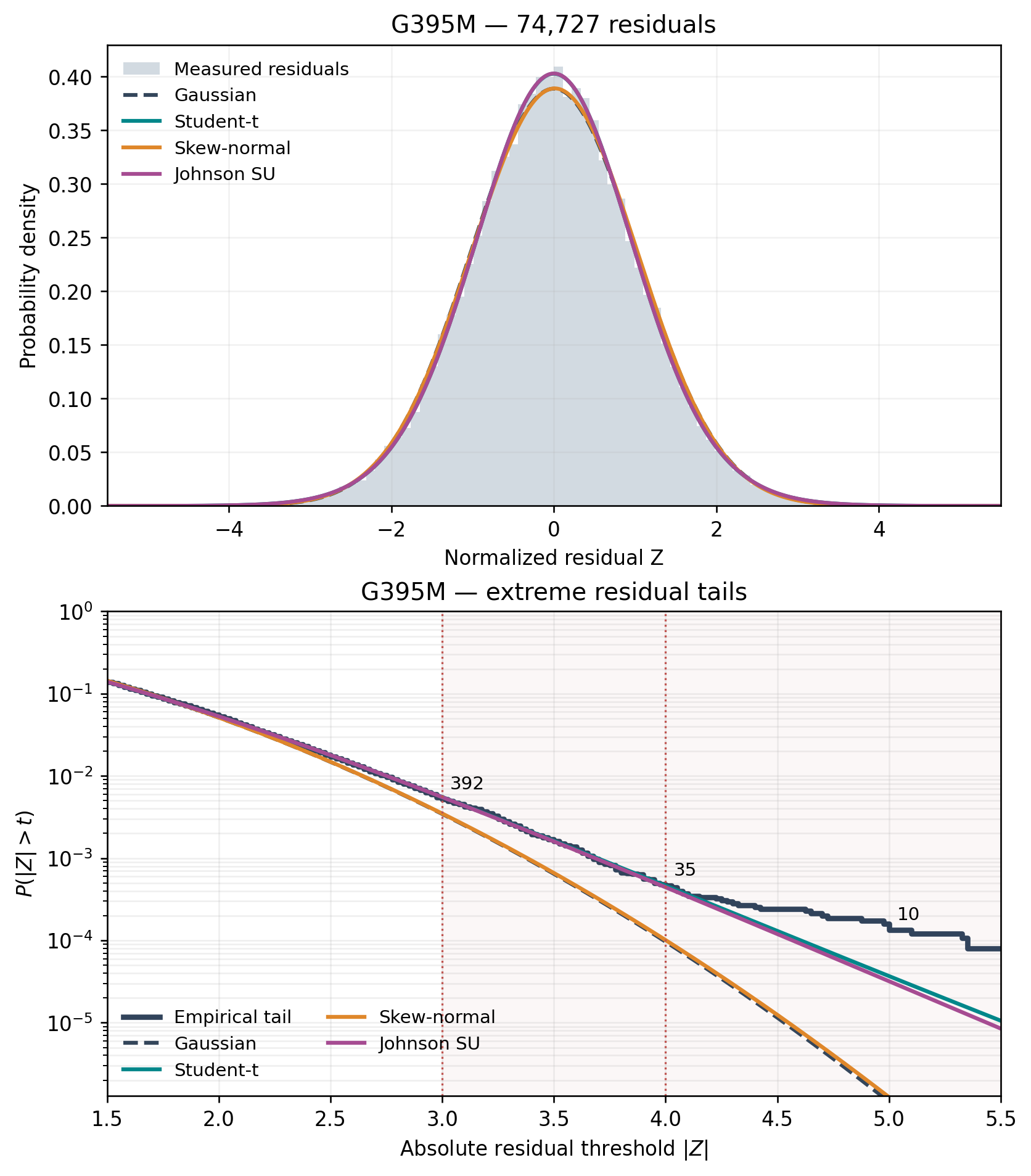}
\caption{Histogram of normalized background residuals in source-free regions in the G140M and G395M cubes, compared with Gaussian, Student-$t$, skew-normal, and Johnson~SU fits. The lower panels use a logarithmic vertical scale to emphasize the tails. The fitted models are descriptive approximations to the empirical residual distribution.}\label{fig:bg}
\end{figure*}

We examined the science and noise cubes of a representative galaxy in our sample (CEERS 749 at $z_{\rm spec} = 7.09$), after removing low-coverage edges and masking identified sources. We chose this target because, being an isolated object, we can retain a larger region for background analysis compared to other targets that are in crowded fields or merging configurations. We independently analyzed the blue (G140M, $0.970$-$1.890~\mu$m) and red (G395M, $2.871$-$5.269~\mu$m) gratings, with noise extensions corrected in order to reproduce the empirical dispersion of the fluxes in source-free regions. 
For both gratings, the cubes are spatially sampled on a grid of $0.05'' \times 0.05''$ spaxels.
For each spectral channel, a constant background was subtracted before characterizing the residuals at spaxel level, normalized to the estimated noise in the channel. 
The final samples comprise $\sim75$k normalized residual measurements (dubbed Z) in the entire cube for both gratings. Figure~\ref{fig:bg} shows the resulting distributions as histograms, together with Gaussian, Student-$t$, skew-normal, and Johnson~SU fits. In both gratings the core is approximately a Gaussian centered on Z$=0$, but the negative and positive tails are systematically more extended than in a Gaussian. In particular, the measured tail probabilities are $P(Z>3)=1.78\times10^{-3}$ and $P(Z>4)=2.05\times10^{-4}$ in G140M, and $2.60\times10^{-3}$ and $2.27\times10^{-4}$ in G395M, compared with Gaussian expectations of $1.35\times10^{-3}$ and $3.17\times10^{-5}$. 
This means that the observed frequency of deviations above $4\sigma$ is approximately $6.5$ times higher than the standard Gaussian expectation in G140M and $7.2$ times higher in G395M.

In order to assess the validity of alternative noise distributions, we compared Gaussian, Student-$t$, skew-normal, and Johnson~SU fits to the normalized background residuals using the Kolmogorov--Smirnov (KS) statistic. In both gratings, the Student-$t$ and Johnson~SU distributions provide substantially better fits, reducing the KS statistic from $0.005$-$0.007$ for a Gaussian to $\sim 0.002$. 
Despite this, none of the fitted distributions accurately reproduces the observed frequency of the largest negative and positive residuals, significantly underestimating the observed positive tails above $5\sigma$. 
In particular, the observed $|Z|>5$ counts remain larger than the Student-$t$ predictions by a factor of $\sim 10$ and $\sim 4$ for G140M and G395M, respectively.

\begin{figure*}[t!]
\centering\includegraphics[width=0.9\textwidth]{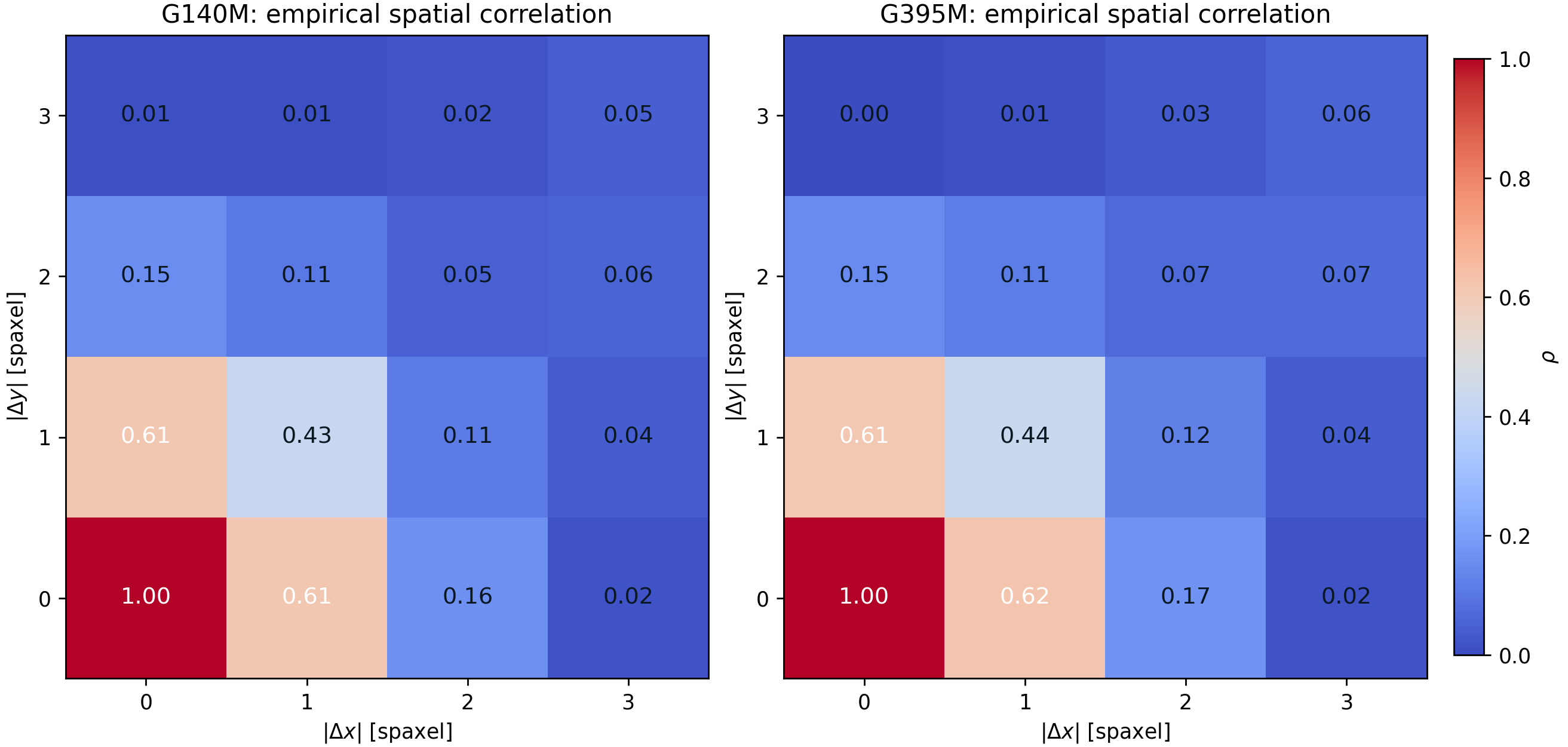}
\caption{Empirical spatial correlation coefficients $\rho$ at selected pixel offsets $(\Delta y,\Delta x)$ for G140M (left) and G395M (right).}\label{fig:corr}
\end{figure*}

Moreover, the normalized residuals are spatially correlated, as shown in Fig.~\ref{fig:corr}. We estimated the correlation from pairs of valid background pixels separated by specified spatial offsets. Axial nearest-neighbor correlations are significant in both gratings, falling substantially at two-spaxel separations and approaching zero at larger offsets. In particular, the measured axial correlations at one-spaxel separation are $\rho(0,1)=0.613$ and $0.619$ for G140M and G395M, respectively. At two-spaxel separation they decrease to $0.163$ and $0.171$. 
Even though spatial noise correlations do not intrinsically produce non-Gaussian residual distributions, the observed heavy tails of the normalized residuals may partly arise from correlated systematic residuals introduced during cube reconstruction or spatially varying noise properties.

Because of the non Gaussianity of the background and of small-scale spatial correlations, it is difficult to generate a synthetic noise that faithfully reproduces both the observed background fluctuations and the frequency of spurious detections. In the next subsection, we therefore perform our simulations of injection and recovery directly on the observed background rather than on synthetic noise realizations. We nevertheless take into account noise correlation when estimating the total significance of an emission line clump detection.

\subsection{General clump detection procedure}\label{app:detection_procedure}

To mitigate non-Gaussian deviations of the background, to detect clumps in an emission line map we required spatially coherent contiguous spaxels rather than an individual spaxel above the desired S/N threshold, following recent emission-line source-finding approaches \citep{mary20,westmeier21}. 
Specifically, we required a spaxel above a predefined S/N, surrounded by at least $N_{\rm tot}$ spaxels, including the peak, above a minimum segmentation threshold. Importantly, these spaxels were required to be directly adjacent to the central peak spaxel, considering only the four immediate neighbours (i.e., 4-connectivity). This additional constraint prevents the selection of highly asymmetric or elongated clumps, which are more likely to arise from noise fluctuations rather than genuine emission-line signals. Finally, we required the total S/N of each clump 
to exceed a specified threshold.
Following \citet{allen15}, we account for the spatial covariance between neighbouring spaxels by propagating both the individual variances and the covariance terms when computing the uncertainty of the integrated flux, resulting in a total detection significance of each clump $C$ as :
\begin{equation}
{\rm S/N}_{C}=\frac{\sum_{i\in C}f_i}{\left[\sum_{i,j\in C}\sigma_i\sigma_j\rho_{ij}\right]^{1/2}},\qquad
\eta_C^2=\frac{\sum_{i,j\in C}\sigma_i\sigma_j\rho_{ij}}{\sum_{i\in C}\sigma_i^2},
\end{equation}
where $f_i$ is the background-subtracted flux of the constructed map, $\sigma_i$ its noise estimate, and $\rho_{ij}$ the empirically calibrated spatial noise correlation coefficient between spaxels $i$ and $j$. 
The factor $\eta_C$ is a noise correction factor from uncorrelated ($\eta_C =1$) to correlated spaxels.  

To understand which thresholds should preferentially be used, we performed simulations with injection of artificial clumps and subsequent recovery with different detection criteria. 
We tested several choices of the peak S/N, the minimum number of connected spaxels, the segmentation threshold, and the covariance-corrected total S/N. In particular, we considered all the combinations of $\mathrm{S/N}_{\mathrm{peak}}=2,3,4$, $\mathrm{S/N}_{\mathrm{total,cov}}=2,3,4,5$, $N_{\rm tot}=2,3,4$ in G140M and $N_{\rm tot}=3,4,5$ in G395M, and segmentation S/N thresholds of $1.5$ and $2.0$.

In the simulations, we injected point-like Gaussian emission lines into the source-masked observed spectral cubes. We considered a line with intrinsic FWHM $=50\,{\rm km\,s^{-1}}$, which becomes $\simeq250\,{\rm km\,s^{-1}}$ when convolved with the instrumental resolution (R$\simeq 1200$). Following the analysis of \citet{jones26}, we assumed a spatial FWHM $=0.16\arcsec$ in G140M and $0.19\arcsec$ in G395M, and randomized subpixel centering. 
The experiment sampled sixty wavelengths per grating and 15 total fluxes between $10^{-20}$ and $2\times10^{-18}\,{\rm erg\,s^{-1}\,cm^{-2}}$, with 24 positions per wavelength - flux pair (i.e., 21600 injections per grating for each set of detection configurations).
For each trial, we reconstructed the 500~km~s$^{-1}$ narrow-band map centered on the injected line and reapplied the detection algorithm. 
Recoveries were matched to the injection positions within $0.2\arcsec$.

Completeness was then measured as the fraction of injections recovered at their expected positions.
We also calculated the \texttt{estimated\_purity} $\widehat{P}$, defined as the number of recovered injections divided by recovered injections plus spurious detections. We note that this quantity is useful for comparing different detection criteria, but should not be interpreted as the true purity of the detected sources, since it depends on the number of artificial lines injected into the data. Moreover, the background cube may also contain some true pre-existing sources. We thus refer to this quantity as a purity proxy. 

By varying the injected flux, we constructed purity - completeness curves for the different configurations. 
We also defined a combined performance metric as :
\begin{equation}
S_{\rm flux}=\frac{1}{\log F_{\max}-\log F_{\min}}\int_{\log F_{\min}}^{\log F_{\max}} C(F)\,\widehat{P}(F)\,\mathrm{d}\log F,
\end{equation}
where $C(F)$ is the completeness, $\widehat{P}(F)$ is the estimated purity proxy, $F_{\min}=1.0\times10^{-20}$ and $F_{\max}=2.0\times10^{-18}\, {\rm erg\,s^{-1}\,cm^{-2}}$ are the minimum and maximum injected line fluxes, respectively, and the integral is approximated numerically over the sampled injection flux grid. This score is higher for detection criteria recovering injected sources while limiting spurious detected clumps. However, it is not a conventional area under the precision - recall curve. 

\begin{figure*}[t]
\centering
\includegraphics[width=0.49\textwidth]{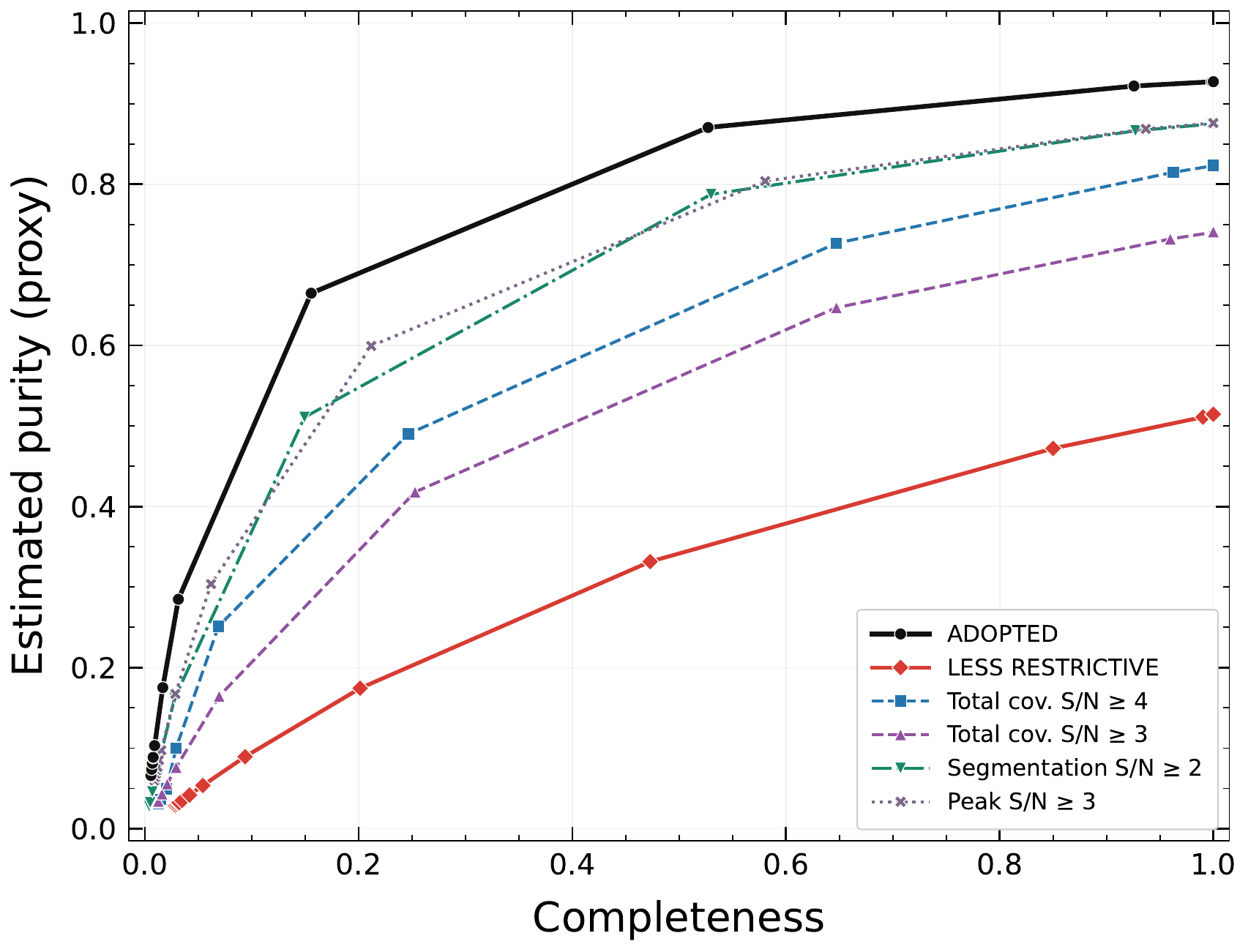}\hfill
\includegraphics[width=0.49\textwidth]{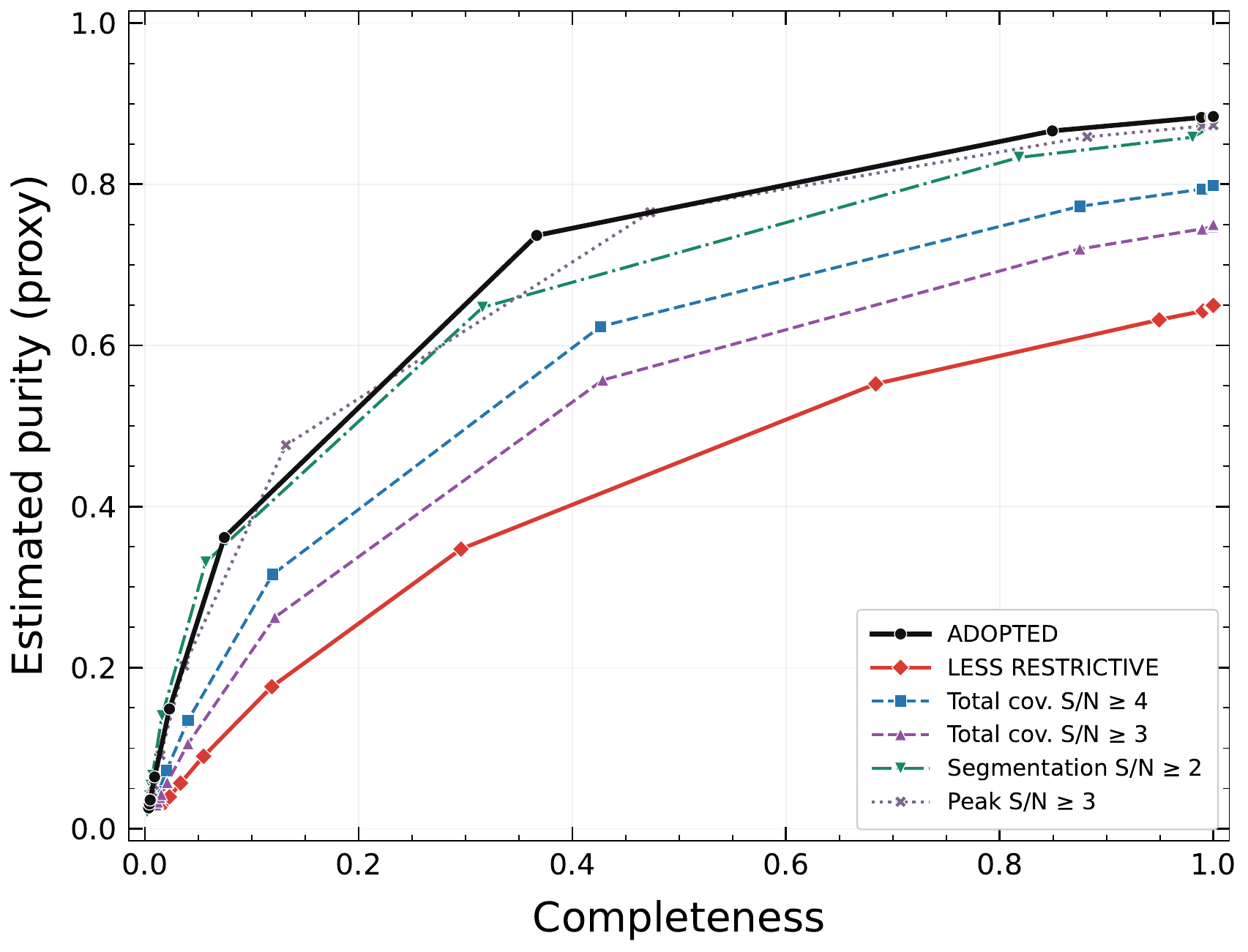}
\caption{Estimated purity proxy versus completeness for representative G140M (left) and G395M (right) detection criteria at varying injected line fluxes. Thick black curves indicate our \texttt{adopted} reference criterion, and thick red curves the \texttt{less restrictive} criterion. The other curves vary the peak threshold, integrated covariance-corrected S/N threshold, and segmentation threshold as indicated in each legend. 
}\label{fig:clump_pr}
\end{figure*}

\begin{table*}[t]
\centering
\caption{Injection-recovery diagnostics for six detection settings shown in the corresponding purity-completeness figures. All settings were evaluated on the same source-masked cubes with 60 valid wavelengths, 15 fluxes, and 24 injection positions per wavelength-flux pair (21600 injections per grating per criterion). $N_{\rm direct}$ is the required number of 4-connected spaxels passing the segmentation S/N threshold, including the peak (at least 3 direct neighbors for G140M and 4 for G395M). Flux limits are in units of $10^{-19}\,\mathrm{erg\,s^{-1}\,cm^{-2}}$. Purity is injection-dependent; background rates are positive clumps per sampled map.}
\label{tab:clump_selection_six_methods}
\resizebox{\textwidth}{!}{%
\begin{tabular}{llccccccccc}
\hline
Grating & Criterion & $Z_{\rm seg}$ & $\mathrm{S/N}_{\rm peak}$ & $N_{\rm direct}$ & $T_{\rm cov}$ & $S_{\rm flux}$ & $F_{50}$ & $F_{80}$ & $F_{90}$ & $\langle N_{\rm bg}^{+}\rangle$/map \\
\hline
G140M & \texttt{adopted} & 1.5 & 4 & 4 & 5 & 0.202 & 6.25 & 8.33 & 9.16 & 0.08 \\
G140M & \texttt{less restrictive} & 1.5 & 3 & 4 & 4 & 0.135 & 4.52 & 6.11 & 7.35 & 1.0 \\
G140M & $T_{\rm cov}\geq 4$ only & 1.5 & 4 & 4 & 4 & 0.170 & 5.61 & 7.75 & 8.73 & 0.35 \\
G140M & $T_{\rm cov}\geq 3$ only & 1.5 & 4 & 4 & 3 & 0.168 & 5.58 & 7.73 & 8.73 & 0.37 \\
G140M & $Z_{\rm seg}\geq 2$ only & 2 & 4 & 4 & 5 & 0.187 & 6.24 & 8.31 & 9.14 & 0.15 \\
G140M & $\mathrm{S/N}_{\rm peak}\geq3$ only & 1.5 & 3 & 4 & 5 & 0.196 & 5.92 & 8.11 & 9.02 & 0.15 \\
\hline
G395M & \texttt{adopted} & 1.5 & 4 & 5 & 5 & 0.420 & 1.57 & 2.0 & 2.37 & 0.13 \\
G395M & \texttt{less restrictive} & 1.5 & 3 & 5 & 4 & 0.333 & 1.18 & 1.67 & 1.92 & 0.6 \\
G395M & $T_{\rm cov}\geq 4$ & 1.5 & 4 & 5 & 4 & 0.383 & 1.50 & 1.94 & 2.24 & 0.27 \\
G395M & $T_{\rm cov}\geq 3$ & 1.5 & 4 & 5 & 3 & 0.358 & 1.50 & 1.94 & 2.24 & 0.35 \\
G395M & $Z_{\rm seg}\geq 2$ & 2 & 4 & 5 & 5 & 0.407 & 1.62 & 2.04 & 2.50 & 0.1 \\
G395M & $(\mathrm{S/N})_{\rm peak}\geq 3$ & 1.5 & 3 & 5 & 5 & 0.417 & 1.45 & 1.91 & 2.20 & 0.15 \\
\hline
\end{tabular}%
}
\end{table*}

In Table~\ref{tab:clump_selection_six_methods}, we report the general metrics of $6$ representative tested detection algorithms. In Fig. \ref{fig:clump_pr} we show instead the purity - completeness curves for the same subset of algorithms. 
Following the analysis of the derived metrics and diagnostics, in this work we adopt as our main detection criterion (dubbed \texttt{adopted} method) $\mathrm{S/N}_{\mathrm{peak}}\geq4$, $\mathrm{S/N}_{\mathrm{total,cov}}\geq5$, and $Z_{\mathrm{seg}}>1.5$, requiring at least four connected spaxels in G140M and five in G395M (including the peak). This criterion maximizes $S_{\rm flux}$ over the tested grid ($S_{\rm flux}=0.2$ and $0.4$ in G140M and G395M), providing the best compromise between completeness and spurious detections rate. The corresponding mean number of positive detected clumps per map is $0.08^{+0.11}_{-0.05}$ for G140M and $0.13^{+0.13}_{-0.07}$ for G395M, where the uncertainties represent 95\% Poisson confidence intervals. 

We additionally consider a \texttt{less restrictive} detection criterion, requiring $\mathrm{S/N}_{\mathrm{peak}}\geq3$, $\mathrm{S/N}_{\mathrm{total,cov}}\geq4$, and connectivity $8$, keeping the remaining parameters unchanged. Compared to the main criterion, we reach a lower flux at $80\%$ completeness of $6 \times10^{-19}\,\mathrm{erg\,s^{-1}\,cm^{-2}}$ in G140M and $2 \times10^{-19}\,\mathrm{erg\,s^{-1}\,cm^{-2}}$ in G395M. However, the mean number of positive spurious detections increases to $1.0^{+0.2}_{-0.3}$ clumps per map in G140M and $0.6^{+0.2}_{-0.2}$ clumps per map in G395M, that is approximately $\times 11$ and $\times 4$ increase in the mean clump detection rate. 
Candidates detected with this more permissive configuration should thus be interpreted with more caution.

Choosing an even lower total S/N threshold than our permissive criterion results in a slight increase of completeness at fixed injected flux, but with a strong reduction in the estimated purity proxy and a higher rate of positive spurious clumps. Similarly, lowering the peak criterion to $\mathrm{S/N}\geq3$ slightly improves completeness but significantly increases the number of spurious detections, producing a poorer S$_{\rm flux}$ score. 
Reducing the number of 4-connected spaxels with S/N$\geq 1.5$ around the peak or requiring a higher segmentation threshold (S/N$\geq 2$) for connected spaxels has milder effects on the completeness, purity and S$_{\rm flux}$ scores compared to the \texttt{adopted} detection algorithm, especially for G395M, while in G140M they yield slightly poorer results. Conversely, we have also verified that requiring larger connected clumps can miss compact, faint sources. We note that the magnitude of these effects differs in general between gratings because of their different spatial PSFs and noise properties.

\begin{figure*}[t]
    \centering
    \includegraphics[width=0.49\textwidth]{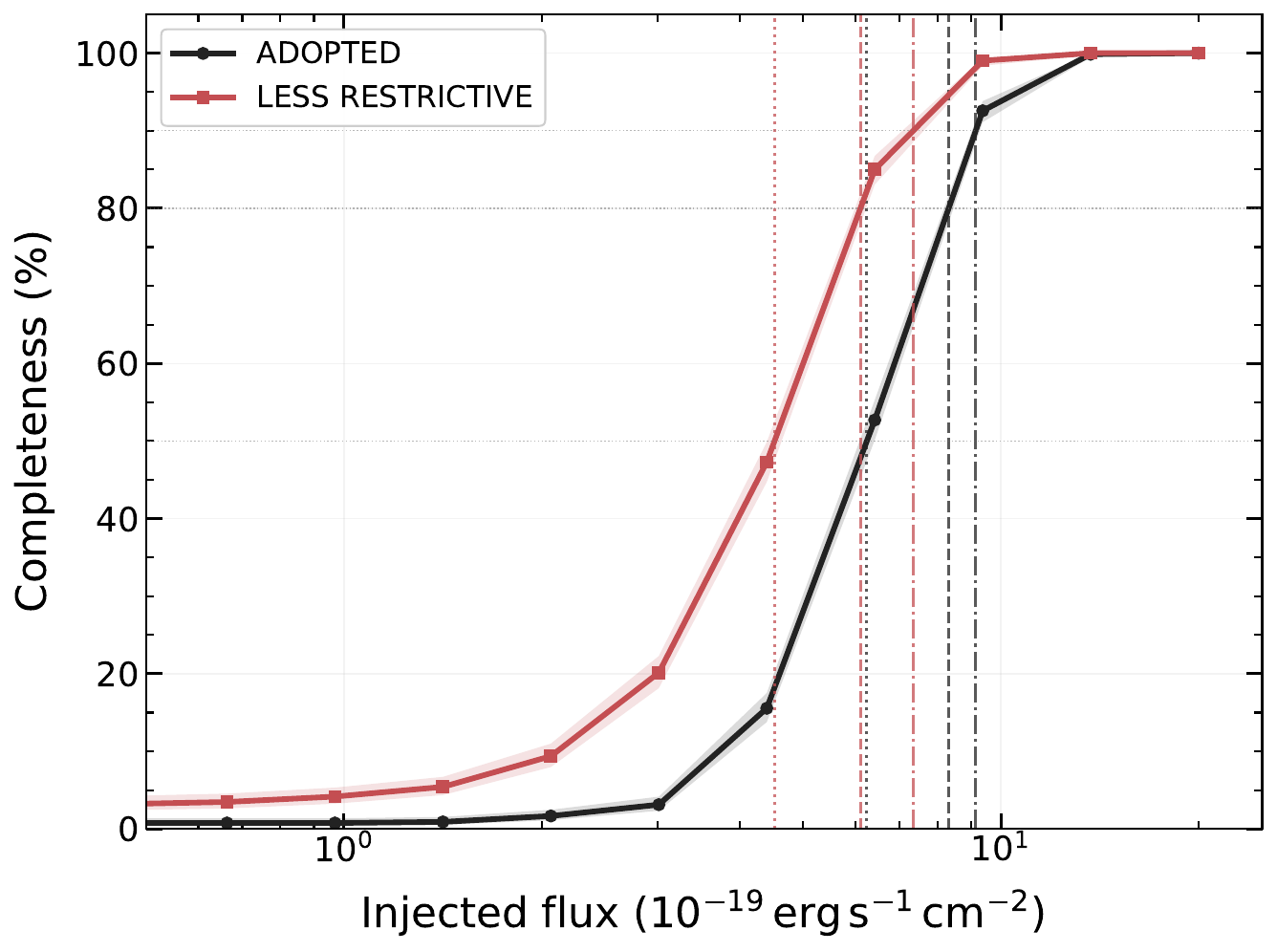}
    \hfill
    \includegraphics[width=0.49\textwidth]{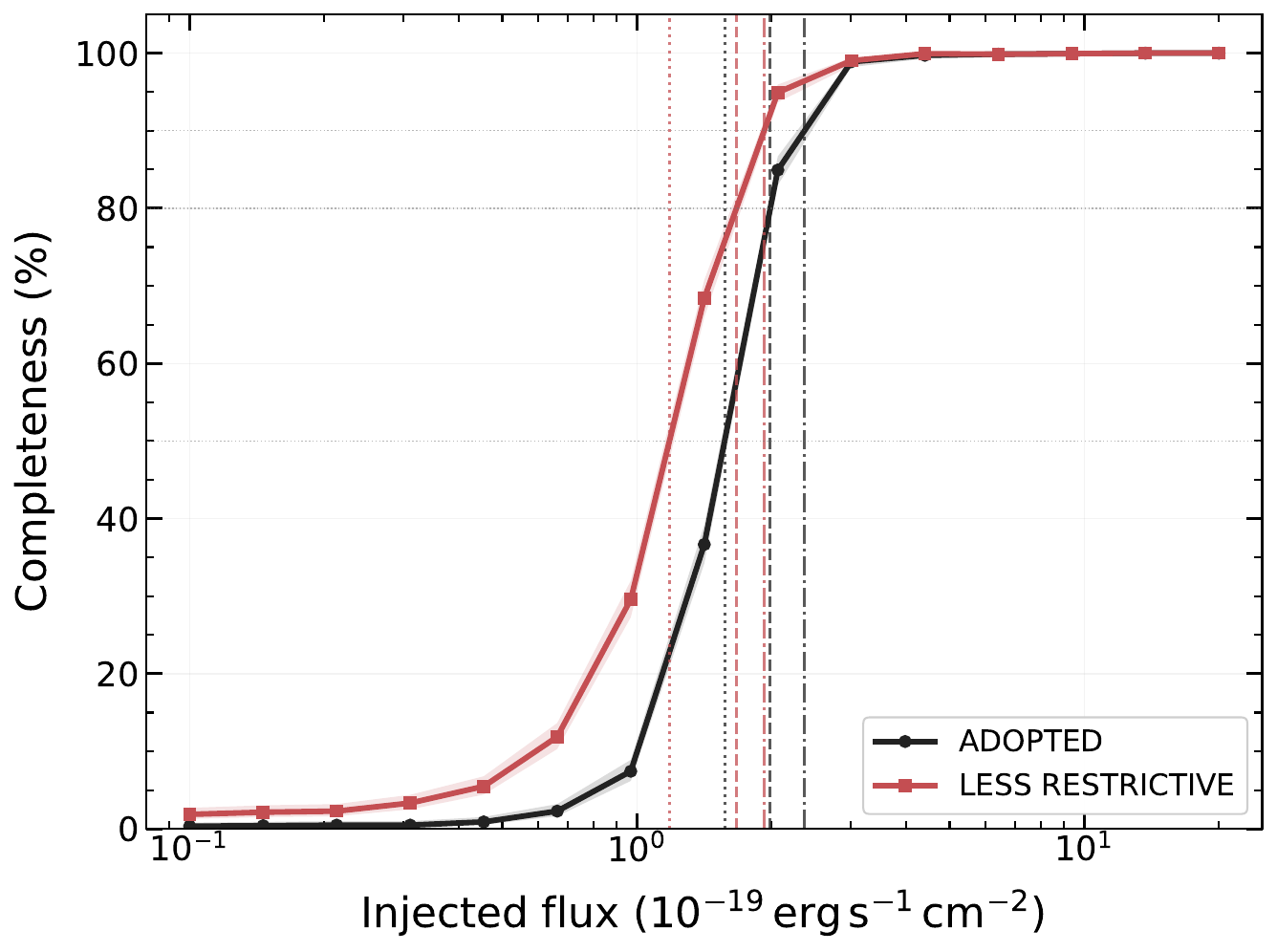}
    \caption{Completeness as a function of injected line flux for the \texttt{adopted} and \texttt{less restrictive} detection criteria, for G140M (left) and G395M (right). The shaded regions indicate approximate pointwise 95\% confidence intervals on the recovery fraction. Vertical lines mark the flux limits corresponding to 50\%, 80\%, and 90\% completeness for each configuration.}
    \label{fig:flux_completeness}
\end{figure*}

\begin{figure*}[t]
    \centering
    \includegraphics[width=0.49\textwidth]{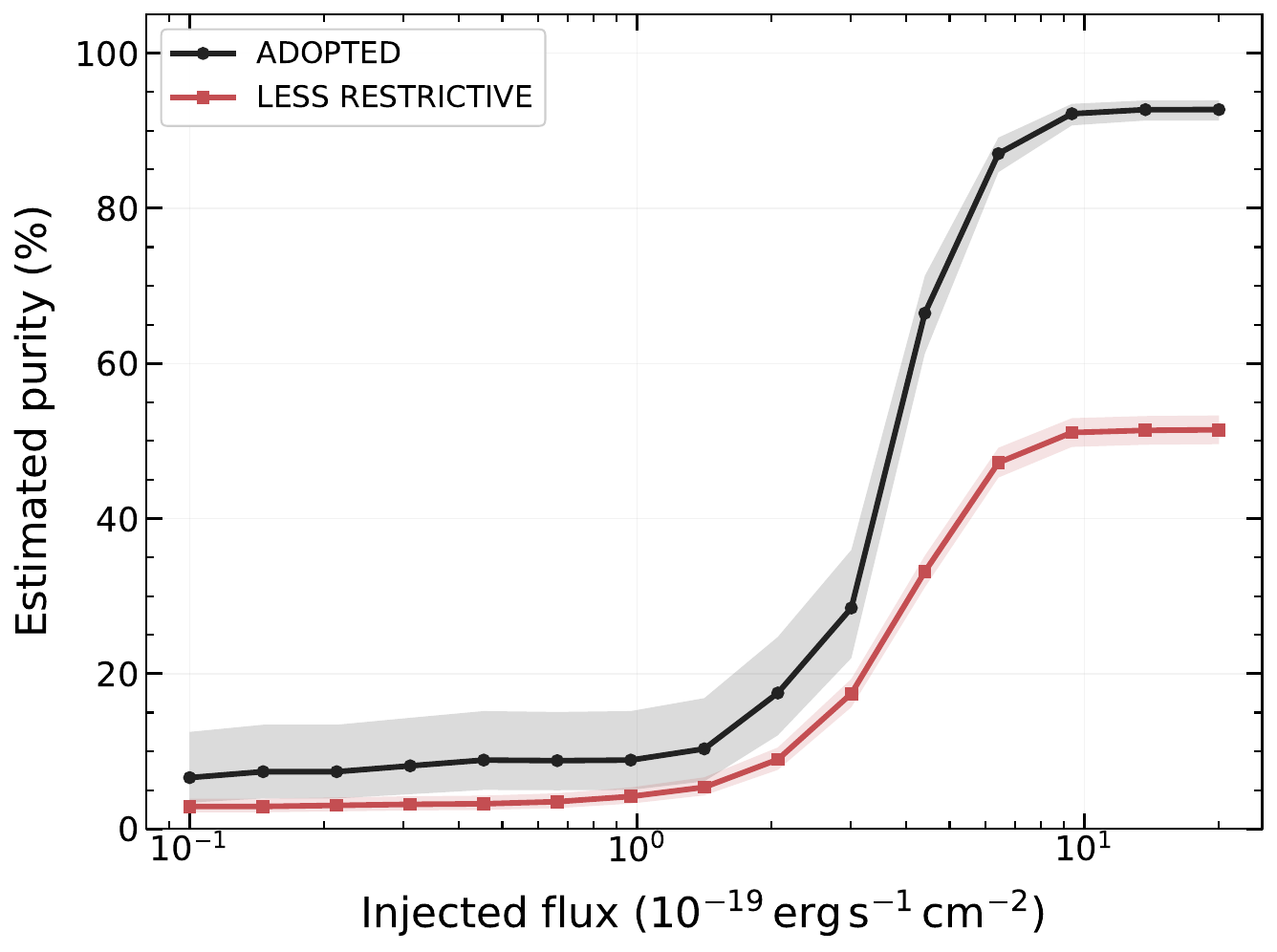}
    \hfill
    \includegraphics[width=0.49\textwidth]{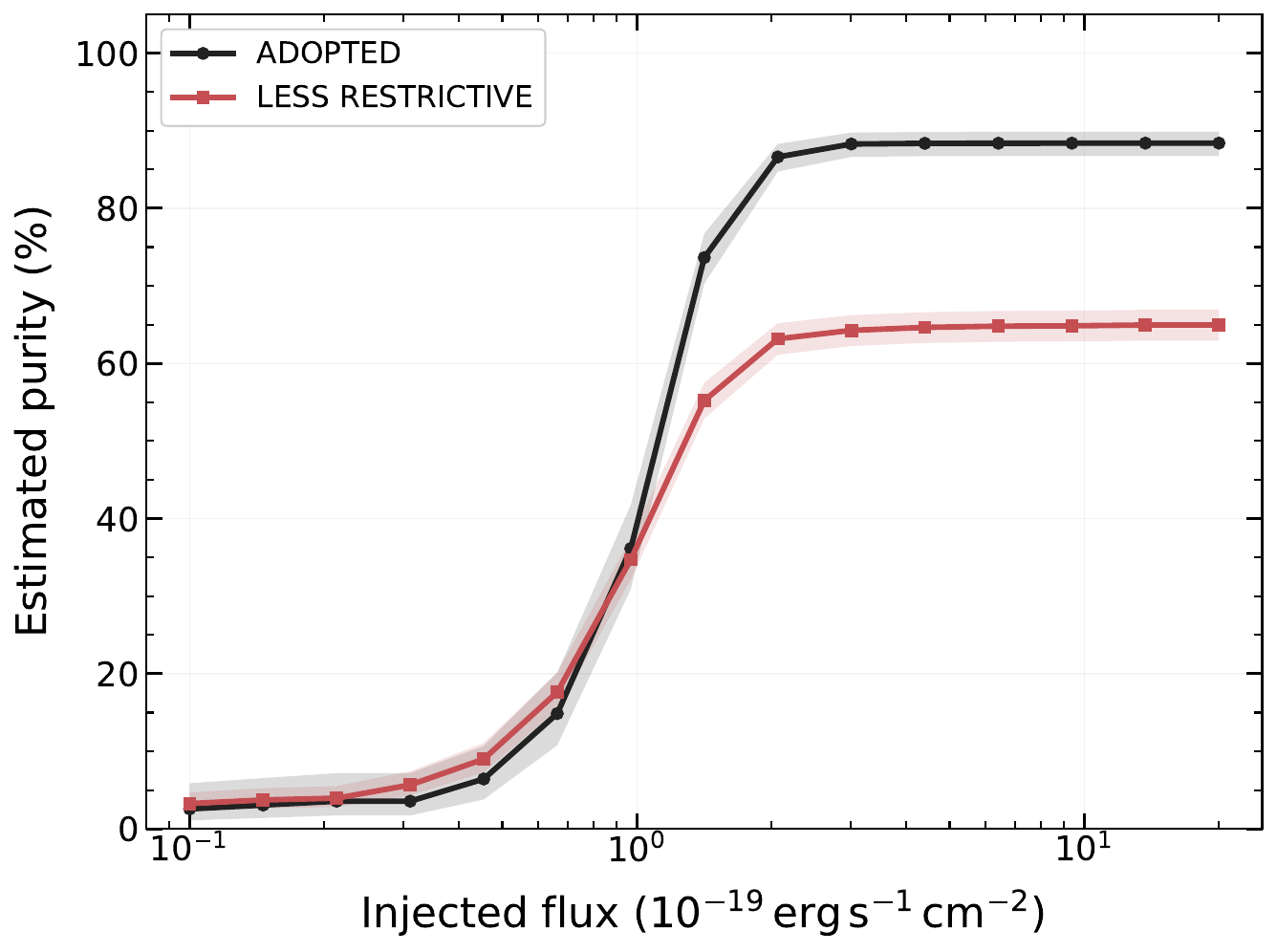}
    \caption{Estimated purity proxy as a function of injected line flux for the \texttt{adopted} and \texttt{less restrictive} detection criteria, for G140M (left) and G395M (right). Shaded regions indicate approximate pointwise 95\% confidence intervals. }
    \label{fig:flux_purity}
\end{figure*}

\begin{figure}[t]
    \centering
    \includegraphics[width=0.95\linewidth]{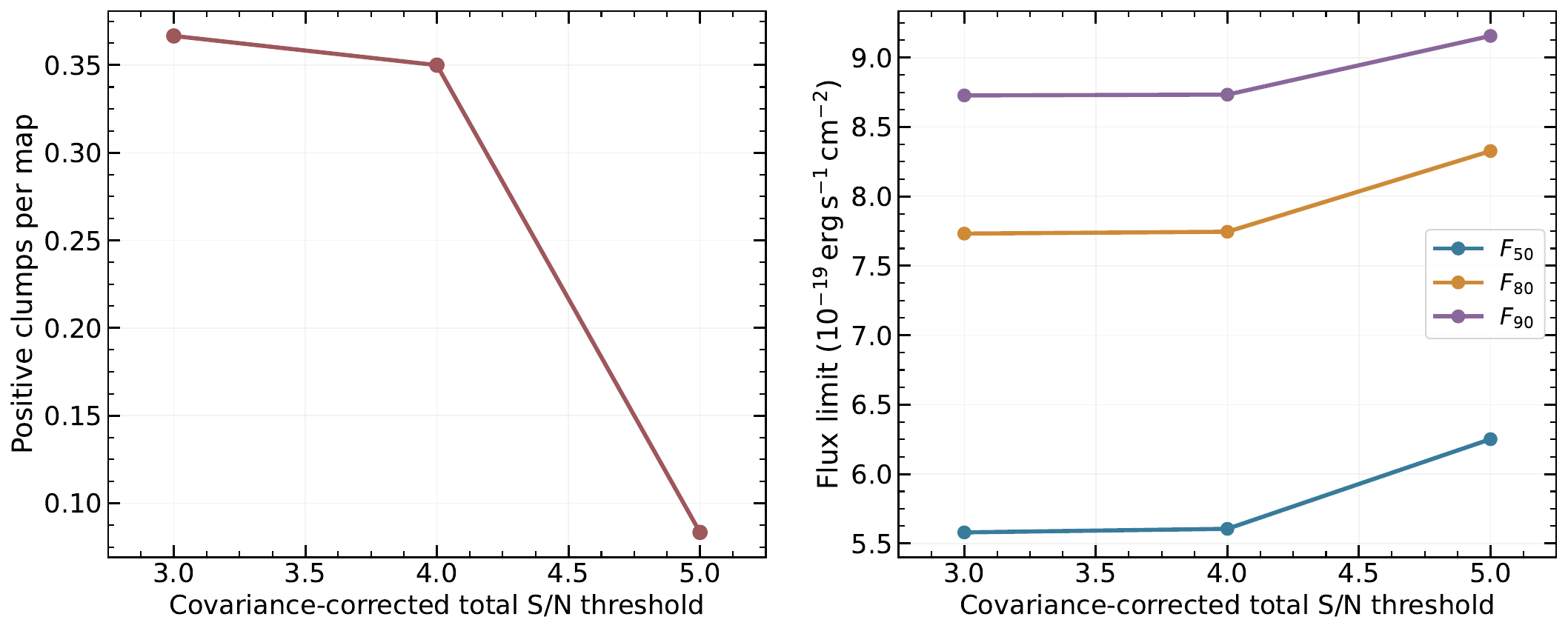}
    \includegraphics[width=0.95\linewidth]{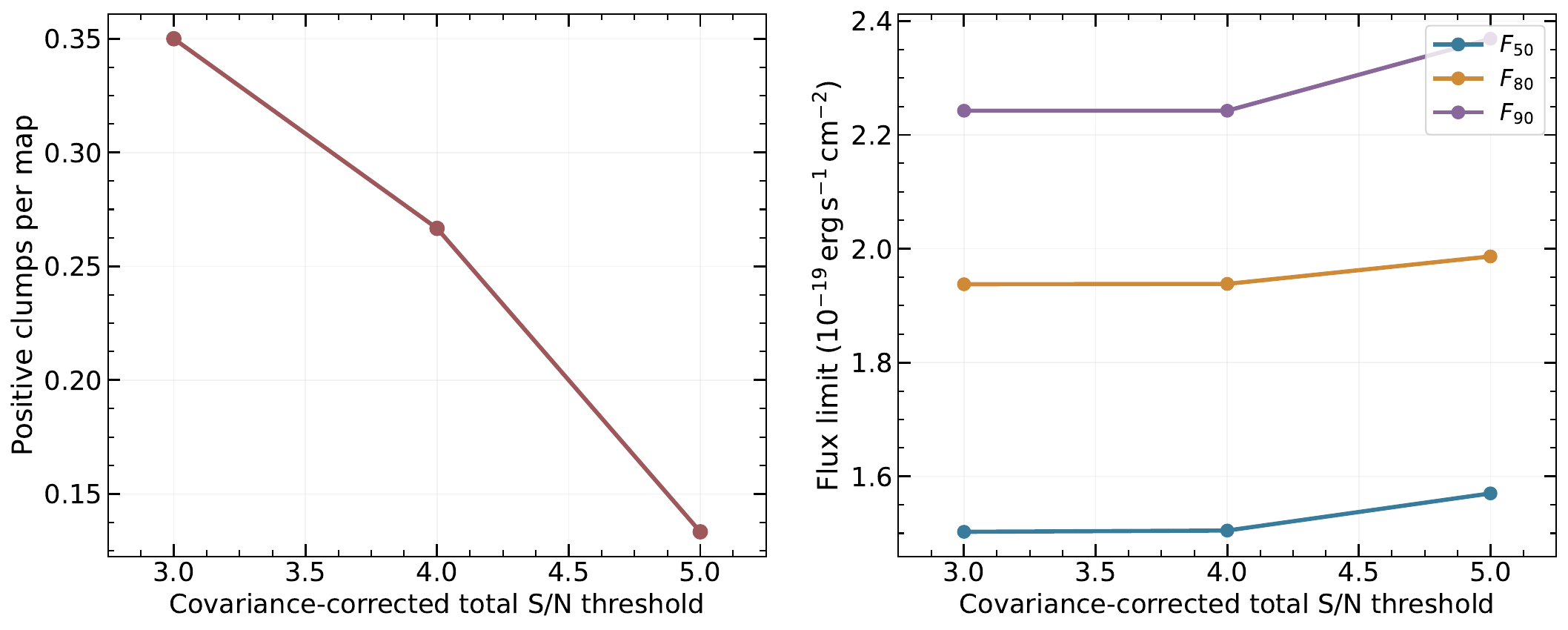}
    \caption{Dependence of various parameters on the covariance-corrected total clump significance threshold, $\mathrm{S/N}_{\mathrm{total,cov}}$, for G140M (top panels) and G395M (bottom panels). For each row, the left sub-panel reports the mean number of positive background clumps detected per map, while the right sub-panel shows the flux limits at 50\%, 80\%, and 90\% completeness. 
    }
    \label{fig:threshold_diagnostic}
\end{figure}

To better characterize the selected detection procedures and derive their corresponding flux limits, we examine completeness and estimated purity as a function of injected line flux for the \texttt{adopted} and \texttt{less restrictive} detection algorithms (Figures~\ref{fig:flux_completeness} and \ref{fig:flux_purity}). In Figure~\ref{fig:flux_completeness}, the 50\%, 80\%, and 90\% completeness levels are then used to derive the empirical flux limits of the survey for G140M (left panel) and G395M (right panel). 
For the \texttt{adopted} detection method, we obtain $F_{80}=8 \times10^{-19}$ and $2 \times10^{-19}\,\mathrm{erg\,s^{-1}\,cm^{-2}}$ for G140M and G395M, respectively. Using the \texttt{less restrictive} criterion improves these limits to $6 \times10^{-19}$ and $1.7\times10^{-19}\,\mathrm{erg\,s^{-1}\,cm^{-2}}$, even though it also leads to an increased number of spurious detections (hence to a lower purity), as highlighted in Fig. \ref{fig:flux_purity}, because it is more sensitive to background fluctuations. 

At the redshift of the representative galaxy, $z=7.07$, and adopting a flat $\Lambda$CDM cosmology with $H_0=67.66\,{\rm km\,s^{-1}\,Mpc^{-1}}$ and $\Omega_{\rm m}=0.30966$, 
it is possible to calculate the corresponding intrinsic \HeII luminosity limits as :
\begin{equation}
\label{eq:heii_luminosity_depth}
\begin{split}
L_{{\rm He\,II},80,{\rm adopted}}&=\frac{4\pi D_L^2 F_{80,{\rm adopted}}}{\mu_{\rm lens}}=\frac{5.1\times10^{41}}{\mu_{\rm lens}}\,{\rm erg\,s^{-1}},\\
L_{{\rm He\,II},80,{\rm less\ restr}}&=\frac{4\pi D_L^2 F_{80,{\rm less\ restr}}}{\mu_{\rm lens}}=\frac{3.8\times10^{41}}{\mu_{\rm lens}}\,{\rm erg\,s^{-1}},
\end{split}
\end{equation}
where $\mu_{\rm lens}$ is the lensing magnification, left as a free parameter. These limits refer to the assumed line width and compact spatial profile. 

In the survey design, the integration times of the targets were rescaled to achieve approximately the same expected \HeII line S/N for a common intrinsic \HeII luminosity (or, equivalently, for a common SFR). This strategy homogenizes the nominal line sensitivity across the sample. For this reason, the results of these injection-recovery simulations can be extended at a first approximation to the entire sample, and can be considered as a representative test for purity and completeness.

We also assess the impact of S/N$_{\rm tot,cov}$ on the mean background-clump detection rate and the flux limits, keeping the other detection criteria unchanged. The results are shown in Figure~\ref{fig:threshold_diagnostic}), respectively in the left and right panel.  
Decreasing the total S/N threshold from $5$ to $3$ generally yields lower flux limits at fixed completeness levels, but at the expense of more positive clumps detected per map on average. However, the improvements on the flux limits are rather modest, with differences of $\sim 20 \%$ in the range of S/N$_{\rm total}$ explored, while the completeness level (from $50\%$ to $90\%$) has a bigger impact on the effective flux limit reached. 

Finally, as a consistency check, we repeated the same exercise with spectral cubes reconstructed with a pixel scale of $0.1\arcsec \times 0.1 \arcsec$. Because of the coarser spatial sampling, the smaller number of spaxels sampling a given source requires some adjustments to the detection criteria, particularly to the minimum number of 4-connected spaxels required for a clump. We suggest adopting $\mathrm{S/N}_{\mathrm{peak}}\geq3$, $\mathrm{S/N}_{\mathrm{total,cov}}\geq5$, and requiring at least two and three connected spaxels (including the peak), with $\mathrm{S/N}_{\mathrm{seg}}\geq1.5$, for G140M and G395M, respectively. With these adjustments, we find broadly comparable flux-recovery limits at similar completeness and purity levels to those obtained with the $0.05\arcsec$ spaxel scale.

Overall, the \texttt{adopted} reference criterion balances completeness and purity, while the \texttt{less restrictive} criterion offers greater sensitivity to faint emission, at the expense of a slightly larger spurious detection rate. We use the former for the primary candidate sample and the latter as a complementary exploratory selection.

\subsection{Global chance-coincidence probabilities with Monte Carlo simulations and random catalog translations}\label{app:coincidence_probabilities_monte_carlo}

We investigated whether background fluctuations could generate two or three spatially coincident off-centered clumps of \HeII, \Hbeta, and Ly$\alpha$. 
We analysed the \HeII + \Hbeta pairs arising from different gratings (i.e., G140M and G395M), the \HeII + Ly$\alpha$ pair within G140M, and the triplet comprising all three wavelengths across the two gratings.
For spatial coincidence we required a separation $\leq0.2\arcsec$ between the peak-S/N spaxels. Cross-grating positions were compared in a common celestial-coordinate frame. Moreover, the coincidence position was unrestricted within the valid overlapping IFU field of view. In this calculation, we did not impose that any of the detected lines is real, that is, all lines were allowed to be spurious. The resulting probabilities are therefore global estimates, not conditioned on the presence of a genuine emission-line detection.

To estimate the probability of chance spatial coincidences, we used the observed science and corrected noise cubes of our representative galaxy in both gratings, after masking sources and field boundaries. No artificial emission lines were injected into the coincidence test.
In this search, we allowed a common velocity offset relative to the systemic redshift of the main galaxy. In particular, we sampled 13 different random offsets within $\Delta z=0.1$, so that we are more sensitive to the background properties close to the expected positions of the lines, and integrated each narrow-band map over 500~km~s$^{-1}$, as explained in Section \ref{sec:clump_detection}. 
Finally, the \texttt{adopted} and \texttt{less restrictive} detection algorithms are applied to each derived map, and the positions of detected positive clumps are recorded for further analysis. 

To construct an empirical null distribution, we kept fixed the catalogue of \HeII detected clumps, and applied independent random two-dimensional periodic translations to the Ly$\alpha$ and \Hbeta catalogues, rejecting translated peak positions outside the corresponding valid field of view. 
A single translation per wavelength family was retained across all velocity offsets in each realization. This preserves the internal spatial associations of detections between adjacent maps while destroying their relative spatial alignment. In each of $100\,000$ realizations made per configuration, we recorded whether at least one qualifying pair or triplet occurred anywhere in the overlapping field and at any sampled velocity offset. Detections at different offsets were not counted as coincident. We estimated the global, unconditional probability as $\widehat P=N_{\rm coinc}/N_{\rm MC}$. A realization contributed at most once to each coincidence category, regardless of the number of matching positions or velocity offsets.

The clump catalogs derived using our \texttt{adopted} detection algorithm produce no eligible positive-clump pairs in the tested maps, so all three Monte Carlo simulations have zero successes in $10^5$ trials, corresponding to a one-sided Poisson $95\%$ upper limit of $0.003\%$. 
For the \texttt{less restrictive} detection algorithm, the Monte Carlo probabilities are $9.3\%$ (\HeII + Ly$\alpha$), $6.5\%$ (\HeII + \Hbeta) and $0.016\%$ (triplet). 

The main advantage of this approach is that it does not require an explicit statistical model of the noise. Extracting detections directly from the observed source-masked cubes and randomly shifting their spatial positions, the method preserves the observed properties of the spurious detections, including their non-Gaussian behavior and internal spatial and spectral correlations. 
We also note that possible long-range spectral correlations between wavelength families are not preserved, and a finer or continuous redshift search could yield different probabilities. We therefore regard the values as empirical estimates of chance spatial coincidence under the adopted search procedure. 
Moreover, these estimates are most representative of the present observing program; different grating configurations or depths may alter the background properties and spurious detection rate.

\subsection{Semi-analytical chance-coincidence probabilities from mean background detection rates}
\label{app:coincidence_mean_rates}

As an independent, approximate comparison with the empirical catalogue-translation Monte Carlo experiment, we estimate the chance-coincidence probabilities from the mean numbers of positive background detections per emission line map. 
For both the \texttt{adopted} and \texttt{less restrictive} detection algorithms, we use the mean positive-clump counts per map measured in Section \ref{app:detection_procedure} (see also Table \ref{tab:clump_selection_six_methods}), denoted by $\bar n_{140}$ for G140M (representative for \HeII and Ly$\alpha$)and $\bar n_{395}$ for G395M (representative for \Hbeta). 

Also in this case, we consider the representative galaxy CEERS 749 and search for a spurious match anywhere in the available field of view and within $\Delta z =0.1$ from the systemic redshift of the central galaxy. 
We approximate the IFU area by $A=28.61\,\mathrm{arcsec}^2$, and impose peak-spaxel separations for a valid match of $0.2\arcsec$. 
Assuming independent, spatially uniform positive-clump locations for the three lines, a spurious clump has an approximate matching probability $f_i=\pi r_i^2/A$ with a second spurious clump at a different wavelength. The expected numbers of chance spurious associations per offset are therefore
\begin{align}
\lambda_{\mathrm{HeII+Ly\alpha}} &\simeq \bar n_{140}^{\,2}\,\frac{\pi r_{\rm Ly\alpha}^2}{A}, \\
\lambda_{\mathrm{HeII+H\beta}} &\simeq \bar n_{140}\bar n_{395}\,\frac{\pi r_{\rm H\beta}^2}{A}, \\
\lambda_{\mathrm{triple}} &\simeq \bar n_{140}^{\,2}\bar n_{395}\,\frac{\pi r_{\rm Ly\alpha}^2}{A}\,\frac{\pi r_{\rm H\beta}^2}{A}.
\label{eq:mean_rate_coincidence_expectations}
\end{align}
For each configuration and coincidence type, we then sum over the $N_{\rm off}=13$ offset maps and apply the rare-event Poisson approximation,
\begin{equation}
\Lambda_{\rm mean}=N_{\rm off}\,\lambda,\qquad
P_{\rm semi,mean}\simeq 1-\exp(-\Lambda_{\rm mean}).
\label{eq:mean_rate_coincidence_probability}
\end{equation}

\begin{table*}[t]
\centering
\caption{Probability of at least one spurious spatial coincidence at any velocity offset from $z_{\rm sys}$ of CEERS 749, anywhere in the valid field of view. The empirical Monte Carlo estimates use 100\,000 spatial catalogue translations per detection algorithm. The semi-analytical values use mean positive background clump rates per map, a common effective area of $28.61\,\mathrm{arcsec}^2$, and circular matching radii of $0.3\arcsec$. Monte Carlo upper limits are one-sided 95\% limits from zero successes, conditional on the empirical catalogues and translation procedure.}
\label{tab:mean_rate_coincidence_comparison}
\begin{tabular}{llcc}
\toprule
Detection algorithm & Coincidence & Empirical Monte Carlo & Semi-analytical (mean rates) \\
\midrule
\texttt{adopted} & \HeII + Ly$\alpha$ & $<0.003\%$ (95\% UL) & $0.02\%$ \\
\texttt{adopted} & \HeII + \Hbeta & $<0.003\%$ (95\% UL) & $0.06\%$ \\
\texttt{adopted} & Triple coincidence & $<0.003\%$ (95\% UL) & $0.000013\%$ \\
\addlinespace
\texttt{less restrictive} & \HeII + Ly$\alpha$ & $9.3\%$ & $3.0\%$ \\
\texttt{less restrictive} & \HeII + \Hbeta & $6.5\%$ & $3.1\%$ \\
\texttt{less restrictive} & Triple coincidence & $0.016\%$ & $0.008\%$ \\
\bottomrule
\end{tabular}
\end{table*}

The results of this procedure are summarized in Table~\ref{tab:mean_rate_coincidence_comparison}, which compares the analytical estimates to the Monte Carlo simulation results. For the \texttt{adopted} detection algorithm, the analytical calculation gives probabilities of $0.02\%$ for \HeII-Ly$\alpha$, $0.06\%$ for \HeII-\Hbeta, and $1.3\times10^{-5}\%$ for the triple coincidence. Combined with the upper limits derived with the Monte Carlo simulations, we conclude that probabilities of a pair coincidence are always lower than $10^{-3}$, while a triple coincidence is always very rare (P $\lesssim 10^{-5}$). 
For the \texttt{less restrictive} selection, the analytic coincidence probabilities are $3\%$, $3.1\%$, and $0.008\%$ for \HeII-Ly$\alpha$, \HeII-\Hbeta, and the triplet, respectively. These are smaller (by factors of approximately $3$, $2$, and $2$) than the corresponding Monte Carlo results, even though they are of the same order of magnitude. Some differences between the two methods are expected as an effect of the several assumptions and approximations. In particular, in the calculations of Equations \ref{eq:mean_rate_coincidence_expectations} and \ref{eq:mean_rate_coincidence_probability}, we are neglecting wavelength-dependent counts, spatial masking, field boundaries, correlations between neighbouring velocity channels and non-uniform spatial distributions of detected clumps, all of which may violate the independence assumption. In addition, the Poisson conversion neglects repeated matches involving the same clumps and is not an exact expression for the probability of at least one match over dependent maps. The latter analytical calculation should therefore be regarded as an approximate consistency check.


\subsection{Test of independent reduction and detection}\label{app:independent_reduction}

To validate the results above, the raw data were reduced a second time with an independent pipeline following a modification of the procedure of \citet{knabel26}, using JWST pipeline version 2.0.0 with the CRDS context \texttt{jwst\_1535.pmap}. The second reduction shares the raw data and produces cubes on the same $0.05\arcsec$ spaxel scale; otherwise no processing code is shared beyond the steps of the standard JWST pipeline. Custom steps of cosmic ray cleaning, $1/f$ noise removal, masking of defective pixels and known MSA failed-open pixels, and in-field background subtraction are performed in addition to the standard pipeline processing.

The primary and independent reductions of test object CEERS 749 were reanalyzed following an independent method for quantifying the noise and detecting line sources. Detection criteria and noise estimation are characterized by a box-sum estimate over a $0.15\arcsec\times0.15\arcsec$ area ($3\times3$ spaxels) in wavelength windows of $\pm250~{\rm km\,s^{-1}}$. The continuum, defined as the median of the wavelength channels 1000 to 3000~${\rm km\,s^{-1}}$ away on both sides of the window, was subtracted from each spaxel. The noise was estimated by taking the robust scatter ($1.4826\,\times$ median absolute deviation) of non-overlapping boxes tiled over the blank field of the data cube, including all spaxels at least $0.5\arcsec$ inside the edge of the field of view and at least $0.5\arcsec$ from the center of the galaxy. These blank-field estimates include correlated noise and are on average about 3 times the noise propagated from the cube's ERR extension. A detection is a box with S/N of 5 or more. Both reductions have blank boxes beyond $5\sigma$ on the positive and negative sides, the non-Gaussian tails discussed in Section~\ref{app:background_statistics}; the primary reduction has fewer of them.

To compare the completeness of the detection method across both reductions and against the primary methods described in Section~\ref{app:detection_procedure}, simulated line sources were injected into the blank fields of the cubes with the same assumptions for the PSF FWHM and LSF as the primary test. Lines were injected at 9 wavelength nodes per grating (8 regularly spaced across 1.2 to 1.4~$\mu$m in G140M and 3.6 to 4.0~$\mu$m in G395M, plus the observed He\,\textsc{ii}\,$\lambda1640$ and H$\beta$ wavelengths at the redshift of CEERS 749). At each node, 13 windows were centered from $-1500$ to $+1500~{\rm km\,s^{-1}}$ in steps of $250~{\rm km\,s^{-1}}$, resulting in a total of 117 line windows per grating. Lines were injected at random blank-field positions, with 16 fluxes and 100 positions per flux in each of the 117 wavelength windows in each grating. The fluxes ranged from $2\times10^{-19}$ to $4\times10^{-18}\,\mathrm{erg\,s^{-1}\,cm^{-2}}$ in G140M and from $5\times10^{-20}$ to $10^{-18}\,\mathrm{erg\,s^{-1}\,cm^{-2}}$ in G395M.

\begin{table}[t]
\centering
\caption{Comparison of the primary and independent reductions of CEERS 749 with the box detection ($0.15\arcsec$ box, $\pm250~{\rm km\,s^{-1}}$ window). Noise is the $1\sigma$ scatter of the blank boxes (median over the 9 wavelengths). $F_{50}$ and $F_{90}$ are the total fluxes of a point source recovered at ${\rm S/N}\geq5$ in 50\% and 90\% of the injections. Fluxes are in units of $10^{-19}\,\mathrm{erg\,s^{-1}\,cm^{-2}}$. The last two columns give the percentage of blank boxes above $+4\sigma$ and $+5\sigma$.}
\label{tab:independent_reduction}
\begin{tabular}{llccccc}
\hline
Grating & Reduction & Noise & $F_{50}$ & $F_{90}$ & $>4\sigma$ & $>5\sigma$ \\
\hline
G140M & primary     & 0.71 & 6.57 & 8.63 & 0.09 & 0.05 \\
G140M & independent & 0.69 & 6.52 & 8.52 & 0.14 & 0.06 \\
G395M & primary     & 0.15 & 1.81 & 2.34 & 0.13 & 0.06 \\
G395M & independent & 0.15 & 1.82 & 2.37 & 0.28 & 0.10 \\
\hline
\end{tabular}
\end{table}

The results are given in Table~\ref{tab:independent_reduction}. The primary and independent reductions and methods are consistent in both noise properties and flux limits.
The blank-field noise of the two reductions agrees within 3\% in both gratings.
The fluxes at 50\% and 90\% completeness agree between the two reductions within 2\%.
They are also close to the limits of the adopted criterion in Table~\ref{tab:clump_selection_six_methods} ($F_{50}=6.25$ and $F_{90}=9.16$ in G140M, $1.57$ and $2.37$ in G395M, in the same units).

At the position of CEERS~749, [O\,\textsc{iii}]\,$\lambda\lambda4960,5008$ and H$\beta$ are detected in both reductions with the box-sum detection criterion of ${\rm S/N}\geq5$ in the same velocity window, while  He\,\textsc{ii}\,$\lambda1640$ is not detected in either reduction in any of the 13 velocity windows. A Pop~III clump would be identified as He\,\textsc{ii}\,$\lambda1640$ emission with co-spatial H$\beta$ emission (within $0.15\arcsec$) at the same velocity offset from the systemic redshift of the central galaxy, and no [O\,\textsc{iii}] emission at the same location. No clump is detected within $1\arcsec$ of the galaxy with ${\rm S/N}\geq5$. The best He\,\textsc{ii} candidates, with $3.5\leq{\rm S/N}<5$, have no H$\beta$ (nor [O\,\textsc{iii}]\,$\lambda5008$) detected with ${\rm S/N}\geq5$ within $0.15\arcsec$ and in any velocity window.

\end{document}